\documentclass[11pt]{article}
\usepackage[margin=1in]{geometry}
\usepackage{amsmath,amssymb,amsthm,mathtools}
\usepackage{xspace}
\usepackage{booktabs,array}
\usepackage{tikz}
\usetikzlibrary{calc,shapes.geometric,shapes.misc}
\usepackage{xurl}
\usepackage[dvipsnames]{xcolor}
\usepackage{hyperref}
\hypersetup{colorlinks=true,linkcolor=NavyBlue,citecolor=OliveGreen,urlcolor=RoyalPurple}
\usepackage{algorithm}
\usepackage[noend]{algpseudocode}
\usepackage{cleveref,thm-restate}
\newtheorem{theorem}{Theorem}[section]
\newtheorem{lemma}[theorem]{Lemma}

\newtheorem{observation}[theorem]{Observation}
\newtheorem{corollary}[theorem]{Corollary}
\theoremstyle{definition}\newtheorem{definition}[theorem]{Definition}
\newcommand{\rank}{{\sf rank}}
\newcommand{\cl}{{\sf cl}}
\newcommand{\OPT}{{\sf OPT}}
\newcommand{\Oh}{\mathcal O}
\newcommand{\E}{\mathbb E}
\newcommand{\eps}{\varepsilon}
\newcommand{\findcand}{{\tt FindCandidates}\xspace}
\newcommand{\peel}{{\tt Peel}\xspace}
\newcommand{\search}{{\tt Search}\xspace}
\newcommand{\fillproc}{{\tt Fill}\xspace}
\newcommand{\MM}{\mathbb M}
\algrenewcommand\textproc{\texttt}
\makeatletter
\providecommand{\theHALG@line}{}
\renewcommand{\theHALG@line}{\thealgorithm.\arabic{ALG@line}}
\makeatother
\newcommand{\SMM}{{\sc Submodular Maximization over a Matchoid}\xspace}
\title{A $(1-1/e-\eps)$ FPT Approximation for Submodular\\ Maximization over Matroid Intersections, and Applications}
\author{Tanmay Inamdar\thanks{Department of Computer Science and Engineering, Indian Institute of Technology Jodhpur, Jodhpur, India. Email: {\tt taninamdar@gmail.com}}}\date{}
\begin{document}\maketitle
\begin{abstract}
We study fixed-parameter approximation algorithms for maximizing a submodular function over the common independent sets of size \emph{exactly} $k$ of $t$ matroids on a common ground set of $n$ elements. We give a deterministic $(1-1/e-\eps)$-approximation for nonnegative submodular functions in time $n\cdot 2^{\Oh((tk^2/\eps)\log(tk/\eps))}$. The same ratio and running time hold if the solution may have any size \emph{at most} $k$. The ratio $1-1/e$ cannot be improved by a deterministic algorithm in time FPT in $k$ in the value oracle model, whereas in polynomial time, only much smaller ratios are known, and if the size must be \emph{exactly} $k$, no constant ratio is achievable already for $t\le2$, under standard assumptions. Our algorithm is a discretized version of the continuous greedy algorithm. To keep the solution feasible, it branches over small sets of candidates in the spirit of representative families, which we compute using independence oracles. We also sketch extensions to knapsack constraints, and derive applications to monotone objectives over common bases of two matroids, exact fairness constraints, and clustering with matroid and budget constraints, such as a $(1+2/e+\eps)$-approximation for {\sc Matroid Median} with a knapsack constraint. Finally, all our results hold for $t$-matchoids, which generalize intersections of $t$ matroids.
\end{abstract}

\vspace{1.5em}
{\small \paragraph{Provenance and Use of AI.} This work started from the question of obtaining a $(1+2/e+\eps)$-approximation for {\sc Matroid Median} in FPT time. By the reduction of Cohen-Addad, Gupta, Kumar, Lee and Li~\cite{CGKLL19}, this requires only a $(1-1/e-\eps)$-approximation for maximizing a monotone submodular function over the common independent sets of size exactly $k$ of two matroids, namely a partition matroid that plays the role of ``color coding'' and an arbitrary matroid (see \Cref{subsec:clustering}). We asked the more general question of \Cref{thm:main} instead. The main intellectual contribution of this paper, namely the candidate sets, the algorithms and their analyses, is due to ChatGPT Astra 6.3, which obtained these results on questions posed by the author. The author guided the research, and worked with Claude Opus 5.5 on simplifying the proofs, improving the presentation, framing the results and finding applications. Claude Opus 5.5 also wrote the Lean formalization of \Cref{thm:main}, which is available at \url{https://github.com/taninamdar/matchoid-fpt-lean}, and the interactive companion notes to this paper, which are available at \url{https://claude.ai/artifact/5GPThP5TQs1GEHG5FK9j5W}. The author has understood and verified most of the technical details, and revised the exposition substantially, but has not verified every proof line by line. \Cref{thm:main}, including its bound on the number of oracle queries, is formally verified in Lean~4 without any {\tt sorry}, whereas the other results, such as the applications in \Cref{sec:applications} and the results in the appendices, are not formally verified. The author takes full responsibility for all claims in this paper.\par}

\newpage
\section{Introduction}\label{sec:intro}
A set function $f:2^U\to\mathbb R$ is \emph{submodular} if the marginal value $f(S+x)-f(S)$ of an element $x$ does not increase when the set $S$ grows, i.e., if $f(S+x)-f(S)\ge f(T+x)-f(T)$ for all $S\subseteq T\subseteq U$ and $x\in U\setminus T$. It is \emph{monotone} if $f(S)\le f(T)$ whenever $S\subseteq T$. Here, $S+x\coloneqq S\cup\{x\}$. Coverage functions, the facility location objective that sums the maximum similarity of every client to a chosen facility, and many objectives in data summarization and influence maximization are monotone and submodular. Cut functions are submodular but in general not monotone. We assume throughout that $f$ is \emph{nonnegative}, i.e., $f(S)\ge0$ for all $S\subseteq U$, and that it is given by a \emph{value oracle}, which returns $f(S)$ for a query set $S$. Maximizing a submodular function subject to a constraint on the solution is a central problem in approximation algorithms, and we refer to the surveys of Krause and Golovin~\cite{KrauseG14} and of Buchbinder and Feldman~\cite{BuchbinderF18} for an overview. Below, we recall the best known ratios for the three most common types of constraints.

\paragraph{Cardinality constraints.} The simplest constraint is a bound $|S|\le k$ on the size of the solution. For a monotone function, Nemhauser, Wolsey and Fisher~\cite{NWF78} showed that the greedy algorithm, which repeatedly adds an element of maximum marginal value, is a $(1-1/e)$-approximation. This ratio is best possible in two ways. Nemhauser and Wolsey~\cite[Theorem~4.1]{NW78} showed that for fixed $k$ and every integer $0\le q<k$, no deterministic algorithm that uses $\Oh(n^{q+1})$ value queries achieves a ratio better than $1-\frac{k-q}{k}\big(1-\frac{1}{k-q}\big)^{k-q}$, which is at most $1-\frac{k-q-1}{ek}$. Thus, for every $\eps>0$, the ratio $1-1/e+\eps$ requires more than $\Oh(n^{q+1})$ value queries for every $q$ with $q+1<e\eps k$. Feige~\cite{Feige98} showed that achieving a better ratio for {\sc Maximum $k$-Coverage}, in which $f(S)$ is the number of points covered by the sets in $S$, is {\sf NP}-hard. For nonnegative functions that are not monotone, the problem is harder. Oveis Gharan and Vondr\'ak~\cite{GharanV11} showed that the ratio $0.491$ requires exponentially many value queries, already under a cardinality constraint, and Feldman and Kuhnle~\cite{FK26} showed that no polynomial-time algorithm in the value oracle model achieves a ratio better than $8/17\approx0.471$, again already under a cardinality constraint. Buchbinder, Feldman, Naor and Schwartz~\cite{BFNS14} obtained constant ratios for nonnegative functions both over the sets of size at most $k$ and over the sets of size exactly $k$.

\paragraph{Matroid constraints.} A \emph{matroid} ${\cal M}=(U,{\cal I})$ consists of a ground set $U$ and a nonempty family ${\cal I}$ of \emph{independent} sets that is closed under subsets and satisfies the exchange property. The \emph{rank} of a set $S\subseteq U$ is the size of a largest independent subset of $S$, and a \emph{flat} is a set $F$ such that adding any element outside $F$ to $F$ increases its rank. The independent sets form the feasible solutions, and the sets of size at most $k$ form a matroid. Matroids also express, for example, partition constraints that bound the number of chosen elements in every part of a partition of $U$. C\u{a}linescu, Chekuri, P\'al and Vondr\'ak~\cite{Calinescu} extended the ratio $1-1/e$ to a matroid constraint and a monotone function. Let $F(x)\coloneqq\E[f(R(x))]$ be the \emph{multilinear extension} of $f$, where $R(x)$ contains every element $u$ independently with probability $x_u$. Their \emph{continuous greedy} algorithm finds a point $x$ in the matroid polytope with $F(x)\ge(1-1/e)\OPT$. Then, pipage rounding converts $x$ into an independent set without loss in expectation. Chekuri, Vondr\'ak and Zenklusen~\cite{CVZ10} gave other lossless rounding schemes for the matroid polytope, and Filmus and Ward~\cite{FilmusW14} obtained the same ratio by a non-oblivious local search. For nonnegative functions, Lee, Mirrokni, Nagarajan and Sviridenko~\cite{LMNS10} obtained the first constant ratio over a matroid, and the best known ratio is $0.401$, due to Buchbinder and Feldman~\cite{BuchbinderF24}, and Chen, Lin, Sun and Zhang~\cite{CLSZ26} obtained the same ratio deterministically. Oveis Gharan and Vondr\'ak~\cite{GharanV11} showed that the ratio $0.478$ requires exponentially many value queries, and the bound of Feldman and Kuhnle~\cite{FK26} above also applies. For the \emph{bases}, i.e., the maximal independent sets, Vondr\'ak~\cite{Vondrak13} showed that no constant ratio can be achieved with polynomially many value queries.

For the intersection of $t\ge2$ matroids, the ratio drops with $t$. For a monotone function, the greedy algorithm is a $1/(t+1)$-approximation~\cite{FNW78}, Lee, Sviridenko and Vondr\'ak~\cite{LSV10} obtained $1/(t+\eps)$ by local search, and the best known ratio is $1/(t/2+o(t))$~\cite{SingerT26}. Already for two matroids, the best known ratio in polynomial time is $1/(2+\eps)$. For nonnegative functions, Lee, Mirrokni, Nagarajan and Sviridenko~\cite{LMNS10} obtained the ratio $1/(t+\Oh(1))$, and Feldman and Ward~\cite{FeldmanW26} obtained the ratio $1/(0.819t+o(t))$ for both monotone and nonnegative functions. For linear objectives over $t$-dimensional matchings, it is {\sf NP}-hard to achieve a ratio of $\omega(\log t/t)$~\cite{HSS06}. For a monotone function over the common independent sets of size exactly $k$ of two matroids, Chekuri, Rohwedder, Singer, Vondr\'ak and Zenklusen~\cite[Theorem~6]{CRSVZ26} showed that no quasi-polynomial-time algorithm achieves the ratio $\omega(\log\log n/\log n)$, assuming ${\sf NP}\not\subseteq\bigcap_{\eps>0}{\sf ZPTIME}(2^{n^\eps})$ and the projection games conjecture. Belgi and Nutov~\cite[Corollary~12]{BN26} obtained an $\Omega(1/\log k)$-approximation for this problem in polynomial time.

\paragraph{Knapsack constraints.} A knapsack constraint assigns a nonnegative cost to every element and requires the total cost of the solution to be at most a given budget. For a monotone function and one knapsack, Sviridenko~\cite{Sviridenko04} obtained the ratio $1-1/e$ by enumerating all sets of three elements and completing each of them greedily by marginal value per unit of cost. Kulik, Shachnai and Tamir~\cite{KST13} extended the ratio $1-1/e-\eps$ to any constant number of knapsacks. Chekuri, Vondr\'ak and Zenklusen~\cite{CVZ10} achieved the same ratio for a matroid together with a constant number of knapsacks. For nonnegative functions, the contention resolution schemes of Chekuri, Vondr\'ak and Zenklusen~\cite{CVZ14} give constant ratios under intersections of matroid and knapsack constraints. For $t$ matroids and one knapsack, Sarpatwar, Schieber and Shachnai~\cite{SSS19} obtained the ratio $(1-e^{-(t+1)})/(t+1)$, and Badanidiyuru, Karbasi, Kazemi and Vondr\'ak~\cite{BKKV20} studied $t$-matchoids with knapsack constraints, with ratios of order $1/t$.

\paragraph{Matchoids.} In this paper, we study a parameterized version of the problem over a matchoid, which generalizes all the matroid constraints above. A \emph{matchoid} consists of matroids on subsets of a common ground set, and a set is feasible if its intersection with each of these subsets is independent in the corresponding matroid. In a \emph{$t$-matchoid}, every element belongs to at most $t$ of the matroids. For example, matchings in a graph form a $2$-matchoid, with a uniform matroid of rank one on the edges at each vertex, $t$-dimensional matchings form a $t$-matchoid, and the common independent sets of $t$ matroids form a $t$-matchoid. We study the following problem.

\medskip
\noindent\fbox{\begin{minipage}{0.95\linewidth}
\textbf{\SMM}\\
\textbf{Input:} A $t$-matchoid $\MM$ on a ground set $U$ of size $n$, a nonnegative submodular function $f:2^U\to\mathbb R_{\ge 0}$, and an integer $k$.\\
\textbf{Task:} Find a feasible set $S$ of size \emph{exactly} $k$ maximizing $f(S)$, or report that none exists.
\end{minipage}}
\medskip

We access the matroids through independence oracles and $f$ through a value oracle. Note that an $\alpha$-approximation returns a feasible set of size exactly $k$ and value at least $\alpha$ times the optimum whenever such a set exists, and reports that no such set exists otherwise. If $t=1$ and $k$ is the rank of the matroid, then the feasible sets of size $k$ are the bases. Similarly, for $t=2$, the feasible sets of size $k$ in the intersection of two matroids of rank $k$ are their common bases.

\paragraph{Fixed-parameter approximation.} The lower bounds above concern instances in which $k$ grows with $n$. For constant $k$, an exhaustive search over the sets of size $k$ solves the problem exactly in time $n^{\Oh(k)}$. This motivates algorithms with running time $g(k)\cdot n^{\Oh(1)}$ for a computable function $g$, i.e., \emph{fixed-parameter tractable} (FPT) in $k$. Such algorithms can achieve ratios that are not possible in polynomial time. We refer to the survey of Feldmann, Karthik C.~S., Lee and Manurangsi~\cite{FKLM20} for an overview of approximation in FPT time. The bound of Nemhauser and Wolsey~\cite{NW78} rules out the ratio $1-1/e+\eps$ also in FPT time, and under the Parameterized Inapproximability Hypothesis (PIH) of Lokshtanov, Ramanujan, Saurabh and Zehavi~\cite{LRSZ20}, so does the reduction of Cohen-Addad, Gupta, Kumar, Lee and Li~\cite{CGKLL19} for {\sc Maximum $k$-Coverage} (see also Karthik C.~S., Lee and Manurangsi~\cite{KLM25}). In FPT time, Huang and Ward~\cite{HuangWard} solved the coverage objective over a matchoid exactly, with the number of covered points as an additional parameter. Doron-Arad, Kulik and Shachnai~\cite{DKS23} obtained an FPT approximation scheme for a linear objective over a $t$-matchoid with a knapsack constraint. For nonnegative functions under a cardinality constraint, Rubinstein and Zhao~\cite{RZ22} obtained the ratio $0.539$ in FPT time. Nematollahi, Vladu and Zhao~\cite{NVZ} obtained a randomized $(1-1/e-\eps)$-approximation for nonnegative submodular functions over the independent sets of a single matroid, in time that is FPT in its rank. Thus, the following question arises: \emph{Can we obtain a $(1-1/e-\eps)$-approximation for nonnegative submodular functions over a $t$-matchoid in time $g(t,k,\eps)\cdot n^{\Oh(1)}$?}

\subsection{Our results}\label{subsec:results}
We answer this question in the affirmative, with a running time linear in $n$.
\begin{restatable}{theorem}{MainTheorem}\label{thm:main}
For any $\eps\in(0,1)$, there is a deterministic $(1-1/e-\eps)$-approximation for \SMM that runs in time $n\cdot 2^{\Oh((tk^2/\eps)\log(tk/\eps))}$.
\end{restatable}
Here, the running time counts oracle queries and arithmetic operations at unit cost, with exact value and independence oracles.
We formally verified \Cref{thm:main} in Lean~4, including its bound on the number of oracle queries, without any {\tt sorry} and using only the standard axioms; the formalization is available at \url{https://github.com/taninamdar/matchoid-fpt-lean}.
 If one is interested in solutions of size \emph{at most} $k$, then one can run the algorithm of \Cref{thm:main} for every $0\le k'\le k$ and return the best solution found, which gives the same ratio within the same time bound. Note that over a matchoid, this variant differs from \SMM even for a monotone function, since a feasible set of size less than $k$ need not extend to a feasible set of size $k$.

Compared with the algorithm of Nematollahi, Vladu and Zhao~\cite{NVZ} for a single matroid, our algorithm applies to every $t$-matchoid, returns solutions of size exactly $k$, and is deterministic. For a single matroid of rank $r$, their running time $n\cdot2^{\tilde\Oh(r/{\sf poly}(\eps))}$ has a better dependence on the rank than our bound $n\cdot2^{\Oh((r^2/\eps)\log(r/\eps))}$. We compare the two approaches in \Cref{subsec:overviewcand}.

In \Cref{sec:knapsack}, we extend our algorithm to knapsack constraints. For a monotone function and one knapsack, we satisfy the budget exactly (\Cref{thm:oneknapsack}). For a nonnegative function and $m$ knapsacks, we violate every budget by a factor of at most $1+\eps$ (\Cref{thm:multiknapsack}). By a simple observation, some violation is necessary for $m\ge2$, unless {\sf FPT} $=$ {\sf W[1]} (\Cref{obs:twoknapsacks}).

\paragraph{Techniques.} Our algorithm is a discretized version of the continuous greedy algorithm of C\u{a}linescu, Chekuri, P\'al and Vondr\'ak~\cite{Calinescu}. It replaces the elements of an optimal solution gradually, by elements of at least the same marginal value, and maintains a random solution. Since the optimal solution is unknown, the algorithm branches over a small set of candidates at every step. The main difficulty is to choose these candidates so that the random solution stays feasible with high probability. For this purpose, we use small sets of candidates in the spirit of representative families~\cite{Lovasz,Marx,Fomin}. We call a set a \emph{flat} of a matchoid if it is a flat of one of its matroids or has at most one element. For elements with weights, a \emph{$q$-candidate set} contains, for every element $x$ and every union $W$ of at most $q$ flats with $x\notin W$, an element outside $W$ that is at least as heavy as $x$. If the matroids have rank at most $k$, then the elements of a partial solution, together with the elements that cannot be added to it, form a union of at most $(t+1)k$ flats. Thus, a $q$-candidate set contains an element that can be added to several given partial solutions at the same time, and by a counting argument, also an element that can be added to a random partial solution with high probability. We compute such sets of size $2^{\Oh(tk\log(tkq))}$, independent of $n$, using independence queries (\Cref{lem:candidates}). The exponent of the running time of \Cref{thm:main} comes from the search tree, which has depth $\Oh(k/\eps)$ and $2^{\Oh(tk\log(tk/\eps))}$ children at every node. We give an overview of the algorithm in \Cref{sec:overview}.

\subsection{Applications}\label{subsec:introapps}
In \Cref{sec:applications}, we derive consequences of our results for problems with exact sizes, nonmonotone objectives, or at least two matroids. For most of these problems, the best known polynomial-time algorithms achieve only smaller ratios, or no constant ratio at all, and for the others, we compare with the closest FPT result. We summarize the main ones in \Cref{tab:applications}. For a monotone objective over the independent sets of one matroid, the ratio $1-1/e$ is achieved in polynomial time~\cite{Calinescu}, so we do not consider this setting.

\begin{table}[t]
\centering
\small
\newcommand{\rowsp}{\rule[-2.3ex]{0pt}{6ex}}
\setlength{\tabcolsep}{5pt}
\begin{tabular}{@{}llll@{}}
\toprule
\textbf{Problem} & \textbf{Previous} & \textbf{Ours} & \textbf{Reference}\\
\midrule
\rowsp Monotone $f$, common bases, $t=2$ & $\Omega\Big(\dfrac{1}{\log k}\Big)$~\cite{BN26} & $1-\dfrac1e-\eps$ & \Cref{cor:commonbases}\\
\rowsp Monotone $f$, fair matroid, exact bounds & $\Omega\Big(\dfrac{1}{\log n}\Big)^{\ast}$~\cite{CRSVZ26} & $1-\dfrac1e-\eps$ & \Cref{cor:fair}\\
\rowsp Monotone $f$, $t$ matroids & $\dfrac{2}{t+o(t)}$~\cite{SingerT26} & $1-\dfrac1e-\eps$ & \Cref{thm:main}\\
\rowsp Nonnegative $f$, $t$ matroids & $\dfrac{1}{0.819t+o(t)}$~\cite{FeldmanW26} & $1-\dfrac1e-\eps$ & \Cref{thm:main}\\
\rowsp Monotone $f$, $t$ matroids, knapsack & $\dfrac{1-e^{-(t+1)}}{t+1}$~\cite{SSS19} & $1-\dfrac1e-\eps$ & \Cref{thm:oneknapsack}\\
\midrule
\rowsp $t$-matchoid constrained {\sc Max-SAT}$^{\P}$ & $-$ & $1-\dfrac1e-\eps$ & \Cref{cor:sat}\\
\midrule
\rowsp {\sc Matroid Median} & $2+\eps^{\dagger\|}$~\cite{CGKLL19} & $1+\dfrac2e+\eps$ & \Cref{cor:median}\\
\rowsp {\sc Matroid Median} with a knapsack & $7.081+\eps^{\ddagger}$~\cite{KLS18} & $1+\dfrac2e+\eps$ & \Cref{cor:median}\\
\rowsp {\sc Matroid $(k,z)$-Clustering} & $\dfrac{3^z+1}{2}+\eps^{\dagger\|}$~\cite{CGKLL19} & $1+\dfrac{3^z-1}{e}+\eps$ & \Cref{subsec:clustering}\\
\bottomrule
\end{tabular}
\caption{\small Main applications. Here, $k$ denotes the size of the solution, and our algorithms run in time FPT in $k$ and $t$. Previous results run in polynomial time, except those marked $\ast$ (quasi-polynomial time) and $\dagger$ (FPT time). A dash means that we are not aware of a previous result. The ratios marked $\|$ are claimed in~\cite{CGKLL19} or follow from its framework, and use a step discussed in \Cref{app:cgkll}. The objective of the problem marked $\P$ is neither monotone nor submodular. The marked result $\ddagger$ is for {\sc Knapsack Median} without a matroid. With a knapsack constraint, the objective is monotone and the budget is satisfied exactly. Our algorithms for the clustering problems are randomized, since the reduction of~\cite{CGKLL19} is randomized.}
\label{tab:applications}
\end{table}

All our applications follow from expressing the constraint as a $t$-matchoid, possibly with knapsack constraints, in which the solution has size exactly $k$. For fairness constraints, we use a matroid studied by El Halabi, Mitrovic, Norouzi-Fard, Tardos and Tarnawski~\cite{ElHalabi20} (\Cref{subsec:fairness}). For clustering, we use the reduction of Cohen-Addad, Gupta, Kumar, Lee and Li~\cite{CGKLL19} to a monotone objective over the sets with one facility per ball. Making one copy of every facility per ball turns matroid and knapsack constraints on the facilities into a $(p+1)$-matchoid with knapsacks (\Cref{subsec:clustering}). In {\sc $(k,z)$-Clustering}, the cost of a client is its distance to the nearest open facility raised to the power $z$, and $z=1,2$ give {\sc $k$-Median} and {\sc $k$-Means}, respectively.

\paragraph{Further related work.} Besides the work discussed above, we briefly survey the work most closely related to our applications. A detailed review of the literature is beyond the scope of this paper.

\emph{Coverage and elections.} Skowron and Faliszewski~\cite{SkowronF17} obtained FPT approximation schemes for {\sc Maximum $k$-Coverage} with bounded frequencies, and applied them to the Chamberlin--Courant voting rule. Sellier~\cite{Sellier23} extended such schemes to a matroid constraint. Inamdar et al.~\cite{IJLSSU24} obtained FPT approximation schemes for {\sc Maximum $k$-Coverage} on $K_{d,d}$-free set systems with matroid and fairness constraints, and Kundu, Saha, Saurabh and Upasana~\cite{KSSU26} studied set systems of bounded semi-ladder index, also with a matroid constraint. Both works also reduce {\sc Max-SAT} with at most $k$ true variables to {\sc Maximum $k$-Coverage}. Fairness and diversity constraints in multiwinner elections were studied by Celis, Huang and Vishnoi~\cite{CelisHV18} and by Bredereck, Faliszewski, Igarashi, Lackner and Skowron~\cite{Bredereck18}.

\emph{Clustering.} In polynomial time, Krishnaswamy, Li and Sandeep~\cite{KLS18} obtained the ratio $7.081$ for {\sc Matroid Median} and $7.081+\eps$ for {\sc Knapsack Median}, improving earlier constant ratios of Swamy~\cite{Swamy16}. Swamy also showed that for the intersection of two matroids, no multiplicative approximation exists unless ${\sf P}={\sf NP}$. In FPT time, Cohen-Addad, Gupta, Kumar, Lee and Li~\cite{CGKLL19} obtained the ratio $1+2/e+\eps$ for {\sc $k$-Median}, and claimed the ratio $2+\eps$ for {\sc Matroid Median} (see \Cref{app:cgkll}). Recently, a preprint of OpenAI~\cite{OpenAI26} obtained the ratio $1+2/e+\eps$ for {\sc $k$-Median} in polynomial time.

\emph{Fairness and summarization.} Fairness constraints on submodular maximization over a matroid were studied by El Halabi, Mitrovic, Norouzi-Fard, Tardos and Tarnawski~\cite{ElHalabi20}, and by El Halabi, Tarnawski, Norouzi-Fard and Vuong~\cite{ElHalabi24}. Data summarization under intersections of matroids, matchoids and knapsack constraints was studied by Mirzasoleiman, Badanidiyuru and Karbasi~\cite{MirzasoleimanBK16} and Badanidiyuru, Karbasi, Kazemi and Vondr\'ak~\cite{BKKV20}, and participatory budgeting with groups of projects by Jain, Sornat, Talmon and Zehavi~\cite{JainSTZ21}.

\emph{Representative families.} Representative families were introduced by Lov\'asz~\cite{Lovasz} for linear matroids, and Marx~\cite{Marx} and Fomin, Lokshtanov, Panolan and Saurabh~\cite{Fomin} studied their computation and applications to parameterized algorithms. Huang and Ward~\cite{HuangWard} constructed representative sets for coverage objectives over matchoids, and Doron-Arad, Kulik and Shachnai~\cite{DKS23} used representative sets for budgeted matchoids with linear objectives. Our candidate sets are a variant of representative families for sets of one element, with respect to unions of flats of several matroids, and we compute them for matroids given by independence oracles.

\paragraph{Organization.} In \Cref{sec:overview}, we give an overview of our techniques. We introduce the preliminaries in \Cref{sec:prelim}. We construct candidate sets in \Cref{sec:rep}. We describe the approximation algorithm in \Cref{sec:alg}, and analyze it in \Cref{sec:analysis}. In \Cref{sec:applications}, we sketch extensions to knapsack constraints and derive applications. We conclude with open questions in \Cref{sec:open}.

\section{Technical overview}\label{sec:overview}
Our algorithm is a \emph{discretized} version of the \emph{continuous} greedy algorithm~\cite{Calinescu}, which we refer to as \emph{concrete greedy}.\footnote{As in the book of Graham, Knuth and Patashnik~\cite{GKP94}, the word ``concrete'' blends ``CONtinuous'' and ``disCRETE''.} In this section, we discuss the main ideas behind \Cref{thm:main}. The algorithm is described in \Cref{sec:alg} and analyzed in \Cref{sec:analysis}, and the candidate sets that it uses are constructed in \Cref{sec:rep}. Here, we often make simplifying assumptions, and we explain afterwards how the actual algorithm removes them. In \Cref{subsec:overviewmain,subsec:overviewrep,subsec:overviewcand}, we consider a monotone function $f$, and in \Cref{subsec:overviewnonmono}, we describe the changes for a nonmonotone function. The algorithm is deterministic, but it is easier to explain in terms of a random set, and at the end of \Cref{subsec:overviewmain}, we explain why no randomness is needed. We also describe the algorithm in terms of an optimal solution $O$, which is unknown to the algorithm, and in \Cref{subsec:overviewmain}, we explain how the algorithm avoids this knowledge. Let $o_1,\ldots,o_k$ be the elements of $O$ in an arbitrary order. For simplicity, we assume that the matroids are loopless and have rank at most $k$. In general, the algorithm deletes the elements that do not form feasible singletons, and truncates every matroid to rank $k$ (\Cref{sec:prelim}).

\subsection{Concrete greedy}\label{subsec:overviewmain}
\paragraph{The random solution.} A natural approach is to replace the elements of $O$ one at a time by elements of at least the same marginal value. However, a replacement can reduce the marginal values of the elements of $O$ that are not yet replaced. Therefore, as in the continuous greedy algorithm, we replace every element of $O$ gradually. The algorithm builds a \emph{random solution} $R$, i.e., a random subset of the ground set, whose expected value increases in every round, as the value of the fractional point does in the continuous greedy algorithm. At the end, we show that some set in the support of $R$ is a good solution.

To describe $R$, the algorithm maintains a table $\Gamma$ with one \emph{row} for every element $o_i$ and $\lambda\coloneqq\lceil4/\eps\rceil$ \emph{columns}, whose cells are initially unfilled. We think of row $i$ as a gradual replacement of $o_i$, in which an unfilled cell stands for $o_i$ and a filled cell holds an element that replaces $o_i$. We write $\Gamma[i,j]$ for the cell in row $i$ and column $j$. An \emph{outcome} is a choice of one cell in every row. Every random set that we consider, such as $R$ below, is determined by the outcome, and we call the set that it takes in a fixed outcome an \emph{outcome} of this random set. The random solution $R$ is given by a uniformly random outcome, i.e., by a uniformly random cell in every row, chosen independently, and it contains the entries of the picked cells that are filled (\Cref{fig:rows}, left). The algorithm proceeds in $\lambda$ rounds, and in round $j$, it fills the cells of column $j$, one row at a time. Filling one cell is called an \emph{update}. Thus, after $j$ rounds, every row contributes an element to $R$ with probability $j/\lambda$. This probability plays the role of time in the continuous greedy algorithm.

Writing an element $y$ in row $i$ increases the expected value of $R$ by $1/\lambda$ times the expected marginal value of $y$ with respect to the elements of $R$ from the other rows (\Cref{obs:increase}). We call this expected marginal value the \emph{weight} of $y$. Suppose that every update can write an element at least as heavy as the corresponding element $o_i$. Then, as in the analysis of the continuous greedy algorithm, every round closes about a $1/\lambda$ fraction of the gap between the expected value of $R$ and $f(O)$. Thus, after $\lambda$ rounds, the expected value is at least $(1-1/e-\Oh(1/\lambda))f(O)$ (\Cref{lem:progress}). Every outcome of $R$ is a set, so unlike in the continuous greedy algorithm, no rounding step is needed. However, the outcomes must be feasible, and we discuss this next.

\begin{figure}[ht]
\centering
\begin{tikzpicture}[x=0.85cm,y=0.65cm,
  cell/.style={draw,minimum width=0.85cm,minimum height=0.65cm,inner sep=0pt,font=\small},
  sel/.style={cell,fill=blue!12,very thick}]
\begin{scope}
\foreach \i/\lab in {1/1,2/2,3/3} \node[font=\small] at (-0.9,-\i) {row $\lab$};
\foreach \j in {1,2,3,4} \node[font=\small] at (\j,0) {$\j$};
\node[cell] at (1,-1) {$y_1$}; \node[sel] at (2,-1) {$y_4$}; \node[cell] at (3,-1) {$\bot$}; \node[cell] at (4,-1) {$\bot$};
\node[cell] at (1,-2) {$y_2$}; \node[cell] at (2,-2) {$y_5$}; \node[cell] at (3,-2) {$\bot$}; \node[sel] at (4,-2) {$\bot$};
\node[sel] at (1,-3) {$y_3$}; \node[cell] at (2,-3) {$y_6$}; \node[cell] at (3,-3) {$\bot$}; \node[cell] at (4,-3) {$\bot$};
\node[font=\small] at (2.5,-4.2) {$R=\{y_4,y_3\}$};
\end{scope}
\begin{scope}[xshift=6.6cm]
\foreach \i/\lab in {1/1,2/2,3/3} \node[font=\small] at (-0.9,-\i) {row $\lab$};
\foreach \j in {1,2,3,4} \node[font=\small] at (\j,0) {$\j$};
\node[cell] at (1,-1) {$y_1$}; \node[sel] at (2,-1) {$y_4$}; \node[cell,text=gray] at (3,-1) {$o_1$}; \node[cell,text=gray] at (4,-1) {$o_1$};
\node[cell] at (1,-2) {$y_2$}; \node[cell] at (2,-2) {$y_5$}; \node[cell,text=gray] at (3,-2) {$o_2$}; \node[sel,text=gray] at (4,-2) {$o_2$};
\node[sel] at (1,-3) {$y_3$}; \node[cell] at (2,-3) {$y_6$}; \node[cell,text=gray] at (3,-3) {$o_3$}; \node[cell,text=gray] at (4,-3) {$o_3$};
\node[font=\small] at (2.5,-4.2) {$H=\{y_4,o_2,y_3\}$};
\end{scope}
\end{tikzpicture}
\caption{\small A table with $k=3$ rows and $\lambda=4$ columns after two rounds. The shaded cells are the cells picked in one outcome, and $\bot$ marks an unfilled cell. Left: the random solution $R$, in which row $2$ contributes no element, since its picked cell is not yet filled. Right: the shadow solution $H$, used only in the analysis, in which every unfilled cell of row $i$ stands for $o_i$ (gray).}
\label{fig:rows}
\end{figure}

\paragraph{Feasibility.} The main difficulty is to keep $R$ feasible, i.e., to ensure that almost all outcomes of $R$ are feasible sets. Hypothetically, suppose that we knew $O$. In the analysis, we maintain a \emph{shadow solution} $H$, which is a random set given by the same outcome as $R$. Initially, $H=O$. Whenever the algorithm writes an element $y$ in a cell of row $i$, the shadow solution replaces $o_i$ by $y$ in the outcomes that pick this cell. Thus, $H$ is obtained from $R$ by letting every picked unfilled cell of row $i$ contribute $o_i$ (\Cref{fig:rows}, right), and $H=R$ once every cell is filled. Consider an update in row $i$, and let $B$ be the random set of the elements of $H$ from the other rows. In every outcome in which $H$ is feasible, $o_i$ can be added to $B$. Suppose that every update writes an element $y$ at least as heavy as $o_i$ such that $B+y$ is feasible with probability at least $1-\delta$. Since the replacement happens only in the outcomes that pick the updated cell, i.e., in a $1/\lambda$ fraction of the outcomes, every update makes $H$ infeasible with probability at most $\delta/\lambda$. Over all $k\lambda$ updates, the final solution is infeasible with probability at most $k\delta$ (\Cref{cor:feasible}). A small probability of infeasibility alone does not suffice, since a few infeasible outcomes with very large values could carry most of the expected value. In \Cref{lem:outcome}, we exclude this by showing that no outcome has value more than $4\lambda^2$ times the expected value. Hence, the infeasible outcomes carry at most a $4\lambda^2k\delta$ fraction of the expected value, which is at most $1/\lambda$ for $\delta\coloneqq1/(4k\lambda^3)$.

\paragraph{Removing the idealization.} The algorithm does not know $O$, and hence it does not know which element to write. Instead, it tries all choices that may be good, in a search tree. The algorithm explores this tree recursively, i.e., for every possible entry, it fills the cell and recurses on the resulting table. Every node of the tree holds a table, and its children correspond to the possible entries of the next cell to be filled. In \Cref{subsec:overviewrep}, we show how to compute a small set of candidates for this entry. It depends only on the current weights, and it contains an element $y$ as above. Thus, some root-to-leaf path of the tree, which we call the \emph{good branch}, writes such an element in every update.

\paragraph{Why the algorithm is deterministic.} Although we described $R$ as a random set, the algorithm never samples. There are $\lambda^k$ outcomes, all with the same probability, and every quantity that the algorithm uses, such as the weight of an element, is an average over these outcomes, which the algorithm computes exactly using value queries. At every leaf of the search tree, the algorithm evaluates the set of every outcome, and it returns the best feasible set found at all leaves. Randomness appears only in the analysis. On the good branch, the expected value of $R$ is large, and the infeasible outcomes carry only a small part of it. Hence, some feasible outcome on the good branch has a large value, and the algorithm returns a set that is at least as good.

\subsection{Candidate sets}\label{subsec:overviewrep}
Recall the flats and $q$-candidate sets from \Cref{sec:intro}. Note that every set of one element is a flat. Let $d\coloneqq(t+1)k$.

\begin{figure}[ht]
\centering
\begin{tikzpicture}[x=1cm,y=1cm,
  vtx/.style={circle,fill=black,inner sep=1.3pt},
  cov/.style={circle,fill=red!18,draw=red!50,inner sep=4.2pt},
  bed/.style={red!70!black,line width=1.6pt},
  oed/.style={green!45!black,very thick,dashed},
  ok/.style={black,thick},
  fail/.style={gray!60,thick,densely dotted},
  yed/.style={blue!70!black,line width=1.3pt}]
\foreach \sh/\lab/\Ba/\Bb/\Bc/\Bd/\fa/\fb/\fc/\fd/\fe in {0/{$B_1$}/1/2/3/4/fail/fail/ok/yed/fail, 4.6/{$B_2$}/4/2/1/4/fail/ok/fail/yed/fail} {
\begin{scope}[xshift=\sh cm]
  \foreach \v in {\Ba,\Bc} \node[cov] at (0,-0.75*\v) {};
  \foreach \v in {\Bb,\Bd} \node[cov] at (2.2,-0.75*\v) {};
  \draw[\fa] (0,-0.75) -- (2.2,-0.75);
  \draw[\fb] (0,-2.25) -- (2.2,-0.75);
  \draw[\fc] (0,-3.0) -- (2.2,-0.75);
  \draw[\fd] (0,-1.5) -- (2.2,-2.25);
  \draw[\fe] (0,-1.5) -- (2.2,-3.0);
  \draw[oed] (0,-1.5) -- (2.2,-0.75);
  \draw[bed] (0,-0.75*\Ba) -- (2.2,-0.75*\Bb);
  \draw[bed] (0,-0.75*\Bc) -- (2.2,-0.75*\Bd);
  \foreach \v in {1,2,3,4} {\node[vtx] at (0,-0.75*\v) {}; \node[vtx] at (2.2,-0.75*\v) {};}
  \node[font=\small,green!40!black] at (-0.4,-1.5) {$o_i$};
  \node[font=\small,blue!70!black] at (2.55,-2.25) {$y$};
  \node[font=\small] at (1.1,-3.6) {outcome \lab};
\end{scope}}
\end{tikzpicture}
\caption{\small Candidates in the $2$-matchoid of matchings in a bipartite graph, which has a uniform matroid of rank one on the edges at each vertex. Every star at a vertex is a flat, and $K(B)$ is the union of $B$ and the stars at the vertices covered by $B$. Left and right: two outcomes $B_1$ and $B_2$ of the random partial solution $B$ (thick), with the vertices that they cover shaded. The edge $o_i$ (dashed) can be added to both. The other edges are the candidates that are at least as heavy as $o_i$, and those that fail for the outcome are dotted. Only $y$ can be added to both outcomes, and \Cref{lem:extend}(i) guarantees such a candidate, since $K(B_1)\cup K(B_2)$ is a union of few flats that does not contain $o_i$. If every candidate failed for many outcomes of $B$, then a few outcomes chosen as in \Cref{lem:extend}(ii) would exclude every candidate.}
\label{fig:extend}
\end{figure}
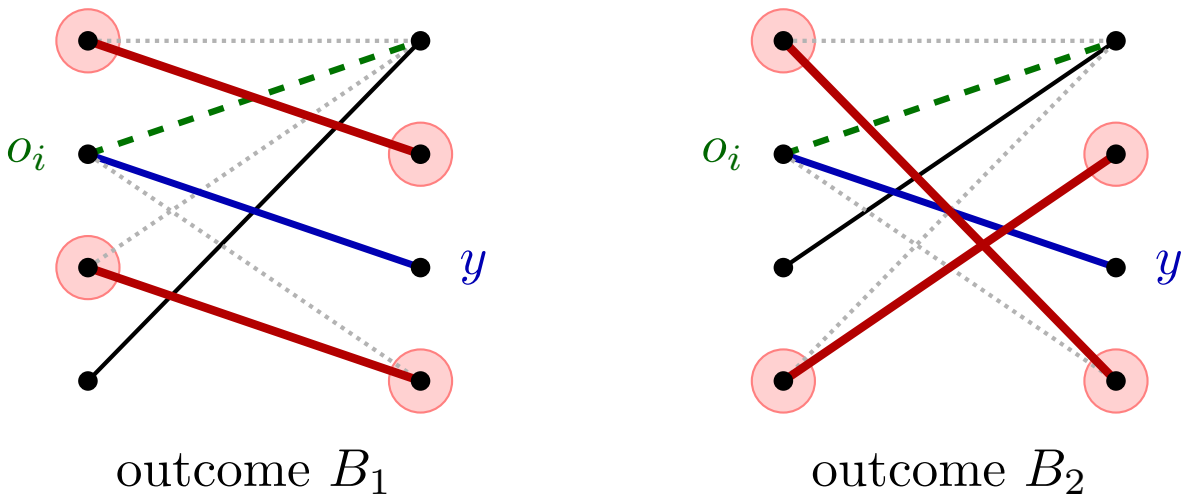

\paragraph{Using candidate sets.} For a feasible set $B$ with $|B|<k$, let $K(B)\coloneqq B\cup\{x : B+x\text{ is infeasible}\}$. By \Cref{obs:block}, $K(B)$ is a union of at most $d$ flats. In our algorithm, the set $B$ from \Cref{subsec:overviewmain} is a random set, i.e., it depends on the outcome, and we need an element at least as heavy as $o_i$ that can be added to $B$ with probability at least $1-\delta$. We first find an element that can be added to several outcomes $B_1,\ldots,B_\nu$ of $B$ (see \Cref{subsec:overviewmain}) at the same time. If $o_i$ can be added to each of them, then $W\coloneqq K(B_1)\cup\ldots\cup K(B_\nu)$ is a union of at most $d\nu$ flats that does not contain $o_i$. Thus, if $q\ge d\nu$, then a $q$-candidate set contains an element outside $W$ that is at least as heavy as $o_i$, i.e., an element that can be added to all of $B_1,\ldots,B_\nu$ (\Cref{lem:extend}(i) and \Cref{fig:extend}). Now, suppose that $o_i$ can be added to every outcome of $B$, and that every candidate at least as heavy as $o_i$ can be added to $B$ with probability less than $1-\delta$. Then, some outcome $B_1$ of $B$ excludes more than a $\delta$ fraction of these candidates, i.e., they cannot be added to $B_1$. Among the remaining candidates, some outcome $B_2$ excludes more than a $\delta$ fraction, and so on. After $\nu\ge(1+\ln|C|)/\delta$ steps, where $C$ is the candidate set, no candidate remains, which contradicts the previous property for $B_1,\ldots,B_\nu$ (\Cref{lem:extend}(ii)). We will show that $\log|C|=\Oh(tk\log(tkq))$, so a value of $q$ polynomial in $tk/\delta$ suffices (\Cref{lem:params}).

\begin{figure}[t]
\centering
\begin{tikzpicture}[
  cand/.style={circle,fill=black,inner sep=1.4pt},
  xel/.style={star,star points=5,star point ratio=2.3,fill=red!75!black,inner sep=1.2pt},
  num/.style={circle,draw,thick,inner sep=0.6pt,font=\scriptsize}]
\begin{scope}
\draw[blue!60!black,thick] (-2.6,0) -- (2.7,0);
\draw[teal!60!black,thick] (-2.4,1.96) -- (1.3,0.48);
\draw[orange!70!black,thick] (1.15,1.84) -- (2.75,0.64);
\foreach \xx in {-2,-1,0,1,2} \node[cand] at (\xx,0) {};
\foreach \p in {(-1.5,1.6),(-0.5,1.2),(0.5,0.8)} \node[cand] at \p {};
\foreach \p in {(1.6,1.5),(2.4,0.9)} \node[cand] at \p {};
\node[num,blue!60!black] at (2.95,0) {1};
\node[num,teal!60!black] at (-2.65,2.06) {2};
\node[num,orange!70!black] at (0.95,2.0) {3};
\node[xel,label={[red!75!black]right:$x$}] at (-2.0,-0.8) {};
\node[font=\small] at (0.2,-1.55) {$x$ passes};
\end{scope}
\begin{scope}[xshift=7.6cm]
\coordinate (o) at (0,0.3);
\draw[blue!60!black,thick,dashed] (1.24,-0.09) -- (0.70,1.40);
\draw[teal!60!black,thick,dashed] (-0.28,1.57) -- (-1.30,0.36);
\draw[orange!60!black,thick,dashed] (-0.96,-0.58) -- (0.60,-0.86);
\foreach \a in {0,40,...,320} \node[cand] at ($(o)+(\a:1.1)$) {};
\node[circle,draw=green!50!black,very thick,inner sep=2.6pt] at ($(o)+(200:1.1)$) {};
\node[green!40!black,font=\small] at ($(o)+(200:1.1)+(-0.3,-0.05)$) {$y$};
\node[xel,label={[red!75!black]above:$x$}] at (-2.3,1.5) {};
\node[font=\small] at (0,-1.55) {$x$ fails};
\end{scope}
\end{tikzpicture}
\caption{\small The test of an element $x$ (red star) against the chosen candidates (dots), in the matroid of points in the plane, i.e., a linear matroid of rank three. Its flats of rank one and two are the points and the lines, and here $q=3$. Left: \peel removes the lines $1,2,3$, which do not contain $x$, and they contain $5$ of the $10$, $3$ of the remaining $5$, and $2$ of the remaining $2$ candidates. Since no candidate remains, $x$ passes. Right: no three of the nine candidates are collinear, so every flat that does not contain $x$ contains at most two of them, fewer than $9/q$. Then, $x$ fails, and every union of $q$ such flats (dashed) misses a candidate $y$, which was chosen before $x$ and is at least as heavy as $x$.}
\label{fig:peel}
\end{figure}
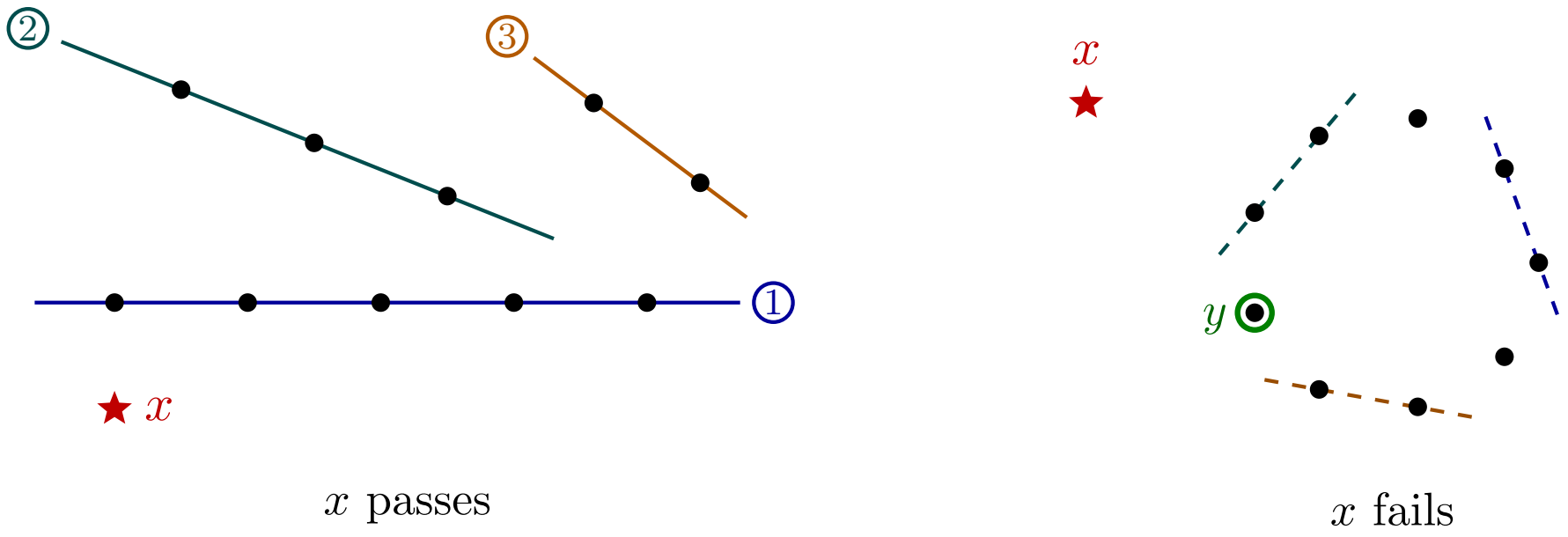

\paragraph{Computing candidate sets.} We illustrate this paragraph in \Cref{fig:peel}. The procedure \findcand (\Cref{alg:rep}) marks every element either as a \emph{candidate} or as \emph{discarded}, in order of nonincreasing weight. Initially, every element is unmarked. The procedure maintains the set $C$ of candidates (initialized to $\emptyset$). While some element is unmarked, the procedure marks an unmarked element of maximum weight as a candidate and adds it to $C$, and then tests every other unmarked element $x$ against $C$, as follows. The procedure \peel repeatedly removes from $C$ a flat that does not contain $x$ and contains at least a $1/q$ fraction of the remaining elements. If no elements remain, i.e., if $C$ is contained in a union of a few flats that do not contain $x$, then $x$ passes the test and stays unmarked. Otherwise, $x$ fails the test and is marked as discarded. When every element is marked, the procedure returns $C$. In \Cref{lem:correctrep}, we show that the output is a $q$-candidate set. Indeed, consider an element $x$ marked as discarded, and let $Y$ be the nonempty set of remaining candidates when \peel stopped. Then, every flat that does not contain $x$ contains fewer than $|Y|/q$ elements of $Y$. Let $W$ be a union of at most $q$ flats that do not contain $x$. Then, $W$ misses some element $y\in Y$. Since $y$ was chosen before $x$, it is at least as heavy as $x$.

\begin{figure}[ht]
\centering
\begin{tikzpicture}[
  dot/.style={circle,fill=black,inner sep=1.3pt},
  cr/.style={star,star points=5,star point ratio=2.3,fill=red!75!black,inner sep=1.2pt}]
\begin{scope}
\fill[blue!20,opacity=0.8] (-1.9,0.2) ellipse (1.1 and 0.75);
\fill[teal!25,opacity=0.8] (0.1,-0.65) ellipse (1.1 and 0.6);
\fill[orange!30,opacity=0.8] (1.9,0.35) ellipse (0.9 and 0.7);
\draw[blue!60!black,thick] (-1.9,0.2) ellipse (1.1 and 0.75);
\draw[teal!60!black,thick] (0.1,-0.65) ellipse (1.1 and 0.6);
\draw[orange!70!black,thick] (1.9,0.35) ellipse (0.9 and 0.7);
\node[blue!60!black] at (-2.9,1.05) {$F_1$};
\node[teal!60!black] at (-1.15,-1.25) {$F_2$};
\node[orange!70!black] at (2.85,1.05) {$F_3$};
\foreach \p in {(-2.4,0.4),(-1.9,-0.1),(-1.4,0.5)} \node[dot] at \p {};
\foreach \p in {(-0.4,-0.6),(0.2,-0.85),(0.6,-0.4)} \node[dot] at \p {};
\foreach \p in {(1.7,0.6),(2.2,0.1)} \node[dot] at \p {};
\node[cr,label={[red!75!black]above:$c_r$}] at (0.2,0.75) {};
\end{scope}
\begin{scope}[xshift=7.3cm,yshift=0.9cm,
  box/.style={draw,rounded corners=2pt,font=\small,inner sep=2.5pt,fill=white},
  level distance=1.05cm,
  level 1/.style={sibling distance=1.55cm},
  level 2/.style={sibling distance=0.5cm}]
\node[box] {$S$}
  child {node[box,draw=blue!60!black,fill=blue!12] {$S\cap F_1$}
     child {node[dot] {}} child {node[dot] {}} child {node[dot] {}}}
  child {node[box,draw=teal!60!black,fill=teal!14] {$S\cap F_2$}
     child {node[dot] {}} child {node[dot] {}} child {node[dot] {}}}
  child {node[box,draw=orange!70!black,fill=orange!16] {$S\cap F_3$}
     child {node[dot] {}} child {node[dot] {}}};
\node[font=\small,anchor=west] at (2.55,0) {$\rank(S)$};
\node[font=\small,anchor=west] at (2.55,-1.05) {$\le\rank(S)-1$};
\node[font=\small,anchor=west] at (2.55,-2.1) {$\le\rank(S)-2$};
\end{scope}
\end{tikzpicture}
\caption{\small The size bound for a single matroid. Left: the flats $F_1$, $F_2$ and $F_3$ from the test of $c_r$ do not contain $c_r$, and their union contains the other elements of $S$ (dots). The sets $S\cap F_j$ may overlap, and none of them contains $c_r$. Every set $S\cap F_j$ spans a flat contained in $F_j$, which does not contain $c_r\in S$, so it has smaller rank than $S$. Right: applying this recursively gives a tree in which the rank decreases along every edge, every node has at most $\beta$ children, and every node contributes at most one element, which gives $|S|\le(\beta+1)^{\rank(S)}$.}
\label{fig:chain}
\end{figure}
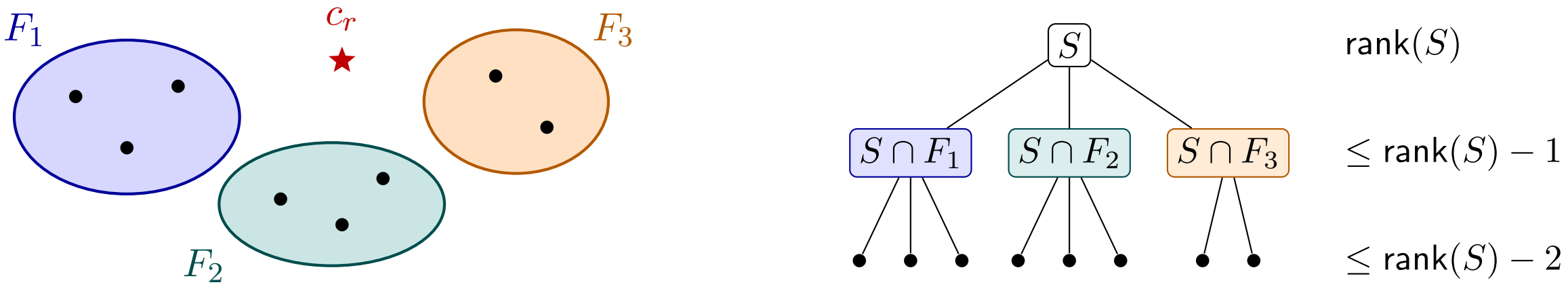

\paragraph{The size bound.} Let $c_1,\ldots,c_m$ be the candidates in the order in which they were chosen. When $c_r$ passed its test against $\{c_1,\ldots,c_{r-1}\}$, every removal shrank the remaining set by a factor of at least $1-1/q$. Hence, for $\beta\coloneqq1+\lceil q\ln m\rceil$, there are flats $F_1,\ldots,F_\beta$, none of which contains $c_r$, whose union contains $c_1,\ldots,c_{r-1}$ (\Cref{lem:cert}). Consider first a single matroid ${\cal M}$, and suppose that all flats are flats of ${\cal M}$. Let $S$ be a set of at least two candidates, and let $c_r$ be the last one. Then, $S-c_r$ is contained in the union of the sets $S\cap F_1,\ldots,S\cap F_\beta$, which may overlap. Since $\cl(S\cap F_j)\subseteq F_j$ does not contain $c_r\in S$, we have $\rank(S\cap F_j)\le\rank(S)-1$, as in \Cref{fig:chain}. By induction on the rank, we obtain $|S|\le(\beta+1)^{\rank(S)}$, and thus $m\le(\beta+1)^k$.

For matchoids, \Cref{lem:potential} carefully defines a potential $\Phi(S)$ with $0\le\Phi(S)\le d$ for every nonempty set $S$ of candidates. Moreover, we show that $\Phi(S\cap F_j)\le\Phi(S)-1$ for every $j$ with $S\cap F_j\neq\emptyset$. Hence, the induction above with $\Phi$ in place of the rank gives $m\le(\beta+1)^d$, and since $\beta\le2+q\ln m$, this gives $m\le(dq+2)^{2d}$ (\Cref{lem:size}). Finally, a test needs to consider only the closures of independent subsets of the remaining candidates, of size at most $k$ (\Cref{lem:generated}). Thus, a candidate set is computed using $n\cdot2^{\Oh(tk^2\log(tkq))}$ independence queries and other operations (\Cref{lem:candidates}).

\subsection{Candidates in the optimal solution}\label{subsec:overviewcand}
Recall that row $i$ corresponds to $o_i$. By \Cref{lem:extend}, the candidate set contains a \emph{good} element $y$, i.e., an element at least as heavy as $o_i$ that can be added to $B$ with probability at least $1-\delta$. Such an element may itself belong to $O$, either as $o_i$ or as the element $o_a$ of another row $a$, and we handle the two cases differently.

\paragraph{Writing $o_i$ in its own row.} Writing $o_i$ in row $i$ does not affect feasibility, since in the outcomes that pick the updated cell, the shadow solution already holds $o_i$. Then, $R$ may contain $o_i$, but an element $o_i$ that belongs to $R$ does not contribute to the gap between the expected value of $R$ and $f(O)$, so the argument of \Cref{lem:progress} still applies.

\paragraph{Elements of other rows.} If $o_a$ is written in a row $i\neq a$, then $o_a$ may appear in two rows of the shadow solution, and the argument for feasibility breaks. Therefore, the algorithm needs a good element that is not one of the other elements of $O$. Since every set of one element is a flat, we can add any $h$ given elements other than $o_i$ to the union $W$ above, and then $q\ge d\nu+h$ suffices (\Cref{lem:branch}). Here, the $k-1$ other elements of $O$ are avoided.

\subsection{Nonmonotone functions}\label{subsec:overviewnonmono}
For a nonmonotone function $f$, three steps of the argument above need changes.

\paragraph{Rare elements.} The progress argument compares $R$ with $R\cup O$, and for a monotone function, it uses that $f(R\cup O)\ge f(O)$. For a nonmonotone function, this may fail. Instead, we use a lemma of Buchbinder, Feldman, Naor and Schwartz~\cite{BFNS14}: if every element belongs to $R$ with probability at most $p$, then the expected value of $f(R\cup O)$ is at least $(1-p)f(O)$ (\Cref{lem:marginal}(i)). Therefore, the algorithm writes every element outside $O$ in at most one cell, so that it belongs to $R$ with probability at most $1/\lambda$. For this purpose, the good element also avoids the at most $\lambda-1$ earlier entries of row $i$, and $h\ge k+\lambda$ suffices (\Cref{lem:branch}).

\paragraph{The blank branch.} Recall that the weight of $o_i$ is its expected marginal value with respect to the elements of $R$ from the other rows. For a nonmonotone function, adding an element may decrease the value, so this weight may be negative, and then even a good element may \emph{decrease} the expected value. However, the progress argument uses only the elements $o_i$ of nonnegative weight, so in this case it suffices that the update does not decrease the expected value. Therefore, every node of the search tree has an additional child, the \emph{blank branch}, in which the cell stays empty forever. In the shadow solution, an empty cell stands for $o_i$, as an unfilled cell does, so feasibility is not affected. The proof of \Cref{lem:outcome} also needs an additional argument for nonmonotone functions, for the rows in which $o_i$ is written in several cells.

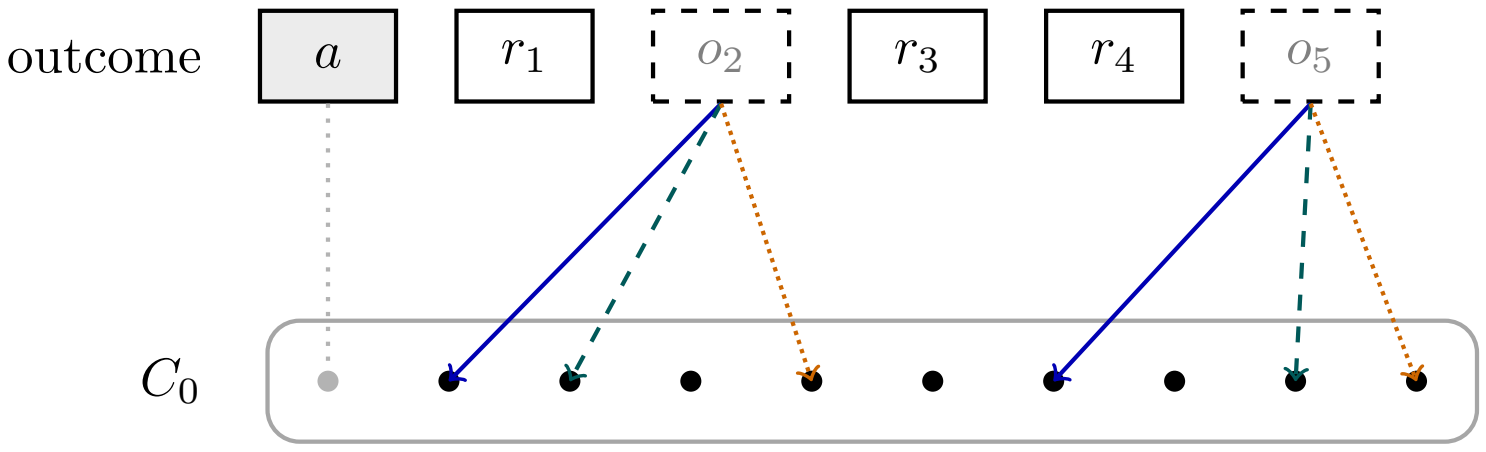
\begin{figure}[ht]
\centering
\begin{tikzpicture}[x=1cm,y=1cm,
  box/.style={draw,thick,minimum width=0.9cm,minimum height=0.6cm,font=\small},
  dot/.style={circle,fill=black,inner sep=1.4pt},
  c1/.style={->,thick,blue!70!black},
  c2/.style={->,thick,dashed,teal!70!black},
  c3/.style={->,thick,densely dotted,orange!80!black}]
\node[box,fill=gray!15] (b0) at (0,0) {$a$};
\node[box] (b1) at (1.3,0) {$r_1$};
\node[box,dashed,text=gray] (b2) at (2.6,0) {$o_2$};
\node[box] (b3) at (3.9,0) {$r_3$};
\node[box] (b4) at (5.2,0) {$r_4$};
\node[box,dashed,text=gray] (b5) at (6.5,0) {$o_5$};
\node[font=\small,anchor=east] at (-0.7,0) {outcome};
\draw[rounded corners=6pt,thick,gray!70] (-0.4,-2.55) rectangle (7.6,-1.75);
\node[font=\small,anchor=east] at (-0.7,-2.15) {$C_0$};
\foreach \i/\xx in {0/0,1/0.8,2/1.6,3/2.4,4/3.2,5/4.0,6/4.8,7/5.6,8/6.4,9/7.2} \coordinate (c\i) at (\xx,-2.15);
\node[dot,fill=gray!60] at (c0) {};
\draw[gray!60,thick,dotted] (b0) -- (c0);
\foreach \i in {1,...,9} \node[dot] at (c\i) {};
\draw[c1] (b2.south) to (c1);
\draw[c2] (b2.south) to (c2);
\draw[c3] (b2.south) to (c4);
\draw[c1] (b5.south) to (c6);
\draw[c2] (b5.south) to (c8);
\draw[c3] (b5.south) to (c9);
\end{tikzpicture}
\caption{\small Completing an outcome of the search, here for $k=6$ and $\lambda=3$. Top: the guessed element $a$ of $A=O\cap C_0$, and the picked cells of the other five rows. The picked cells of rows $2$ and $5$ are empty, and the shadow solution holds $o_2$ and $o_5$ there (dashed). Bottom: the reserve set $C_0$, which contains $a$. Every color and line style is one completion, which replaces $o_2$ and $o_5$ by elements of $C_0$ such that the solution remains feasible. The completions avoid $A$ and add pairwise disjoint sets of elements, so a uniformly random completion adds every element with probability at most $1/\lambda$.}
\label{fig:complete}
\end{figure}

\paragraph{Completing the solution.} If the picked cell of row $i$ is empty, then $R$ gets no element from row $i$. Thus, an outcome of $R$ may have fewer than $k$ elements, whereas the problem asks for exactly $k$ elements, and the shadow solution does hold the unknown element $o_i$ in this row. To fill these positions, the algorithm computes a \emph{reserve set} $C_0$ before the search, by running \findcand with weight $0$ on every element. Since all weights are equal, $C_0$ has the following property, by \Cref{lem:extend}(i) with $\nu=1$: if an element $x$ can be added to a feasible set $B$, then $C_0$ contains an element that can be added to $B$ and that is not one of $h$ given elements other than $x$.\footnote{Thus, $C_0$ plays the role of a representative family~\cite{Lovasz,Marx,Fomin} of the sets of one element.} Consider an outcome in which the shadow solution is feasible. We replace the missing elements $o_i$ one at a time. Let $B$ be the current set without $o_i$. Since $o_i$ can be added to $B$, the set $C_0$ contains an element $y$ that can be added to $B$, and we replace $o_i$ by $y$. The result is a feasible set of size $k$ that consists of the elements of $R$ and elements of $C_0$. The algorithm does not know which elements to choose, but since $|C_0|\le2^{\Oh(tk\log(tk/\eps))}$ (\Cref{lem:size}), at every leaf, it tries every way to fill the missing positions with elements of $C_0$ (\Cref{fig:complete}).

Due to nonmonotonicity, the added elements may decrease the value. To bound this loss, we construct $\lambda$ such completions, and every completion avoids the at most $k\lambda$ elements added by the earlier ones. Then, a uniformly random completion adds every element with probability at most $1/\lambda$, so by \Cref{lem:marginal}(i), one of them has value at least $1-1/\lambda$ times the value of the outcome (\Cref{lem:complete}). This argument requires that the missing elements $o_i$ are never among the avoided elements, which holds if they lie outside $C_0$. Therefore, the algorithm guesses the set $A\coloneqq O\cap C_0$, for which there are at most $(|C_0|+1)^k$ choices, keeps $A$ in the solution, and runs the search outside $C_0$ with $k-|A|$ rows. In \Cref{sec:analysis}, $O$ denotes the set of elements of the optimal solution outside $A$.

Every root-to-leaf path of the search tree performs at most $k\lambda$ updates, and every node has $2^{\Oh(tk\log(tk/\eps))}$ children. Together with the $2^{\Oh(tk^2\log(tk/\eps))}$ guesses of $A$, this gives the running time of \Cref{thm:main}.

\paragraph{Comparison with the algorithm of Nematollahi, Vladu and Zhao.} Nematollahi, Vladu and Zhao~\cite{NVZ} obtained a randomized $(1-1/e-\eps)$-approximation for nonnegative submodular functions over the independent sets of a matroid of rank $r$, in time $n\cdot2^{\tilde\Oh(r/{\sf poly}(\eps))}$. Their algorithm and ours deal with a nonmonotone objective in a similar way. First, every element outside $O$ belongs to the random solution with small probability, which bounds the loss of the optimal solution by \Cref{lem:marginal}(i). Their algorithm ensures this by sampling the candidates at a low rate, and ours by writing every element outside $O$ in at most one cell. Second, both algorithms guess elements of an optimal solution. Their algorithm branches over the subsets of a small set of elements of high marginal value, and ours guesses the elements of $O$ in the reserve set.

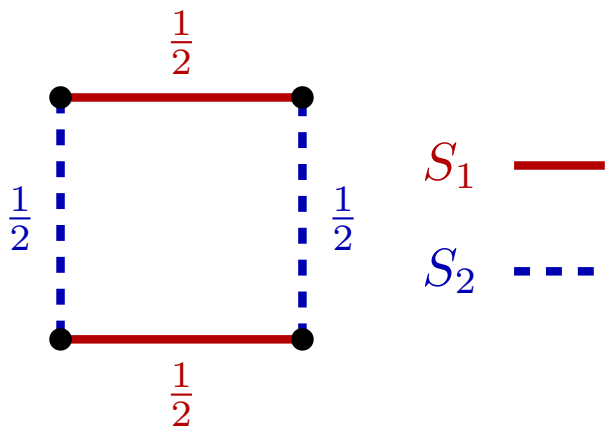
\begin{figure}[ht]
\centering
\begin{tikzpicture}[x=1cm,y=1cm,dot/.style={circle,fill=black,inner sep=1.5pt}]
\coordinate (p1) at (0,0); \coordinate (p2) at (1.6,0); \coordinate (p3) at (1.6,1.6); \coordinate (p4) at (0,1.6);
\draw[red!70!black,line width=1.6pt] (p1) -- node[below,font=\small]{$\tfrac12$} (p2);
\draw[red!70!black,line width=1.6pt] (p3) -- node[above,font=\small]{$\tfrac12$} (p4);
\draw[blue!70!black,line width=1.6pt,dashed] (p2) -- node[right,font=\small]{$\tfrac12$} (p3);
\draw[blue!70!black,line width=1.6pt,dashed] (p4) -- node[left,font=\small]{$\tfrac12$} (p1);
\foreach \p in {p1,p2,p3,p4} \node[dot] at (\p) {};
\node[red!70!black,font=\small,anchor=east] at (2.9,1.15) {$S_1$};
\draw[red!70!black,line width=1.6pt] (3.0,1.15) -- (3.6,1.15);
\node[blue!70!black,font=\small,anchor=east] at (2.9,0.45) {$S_2$};
\draw[blue!70!black,line width=1.6pt,dashed] (3.0,0.45) -- (3.6,0.45);
\end{tikzpicture}
\caption{\small The perfect matchings $S_1$ (solid) and $S_2$ (dashed) of a cycle on four vertices, and their average $x$. Every matching is contained in $S_1$ or in $S_2$, so no matching of value $F(x)=\frac32$ exists.}
\label{fig:cycle}
\end{figure}

The two algorithms differ in how they obtain a feasible set. The algorithm of Nematollahi, Vladu and Zhao builds a point $x$ that is the average of independent sets $S_1,\ldots,S_N$. By the rounding schemes for the matroid polytope~\cite{Calinescu,CVZ10}, some independent set $X\subseteq S_1\cup\ldots\cup S_N$ satisfies $f(X)\ge F(x)$, where $F$ is the multilinear extension of $f$, and the algorithm finds such a set by exhaustive search. This step does not extend to the intersection of two matroids. For example, let $S_1$ and $S_2$ be the two perfect matchings of a cycle on four vertices, let $x$ be their average, and let $f(X)$ be the number of indices $i\in\{1,2\}$ with $X\cap S_i\neq\emptyset$. Then, $F(x)=2\cdot\frac34=\frac32$, whereas every matching is contained in $S_1$ or in $S_2$, and hence has value at most $1$ (\Cref{fig:cycle}). Our algorithm does not use a fractional point. Instead, the rows and the reserve set provide exactly $k$ elements, and the shadow solution controls feasibility one update at a time, in every $t$-matchoid.

\section{Preliminaries}\label{sec:prelim}
In this section, we introduce the notation and recall the facts used in the proofs. For a positive integer $j$, let $[j]\coloneqq\{1,\ldots,j\}$. For a set $X$ and an element $x$, we write $X+x\coloneqq X\cup\{x\}$ and $X-x\coloneqq X\setminus\{x\}$. We write $\log$ for the logarithm to base two and $\ln$ for the natural logarithm. Throughout, we assume that $k\ge1$, since for $k=0$ the empty set is the only solution, and we omit similar degenerate cases in the proof sketches.

\paragraph{Matroids and matchoids.} A \emph{matroid} is a pair ${\cal M}=(E,{\cal I})$, where ${\cal I}$ is a nonempty hereditary family of subsets of $E$ satisfying the augmentation axiom. We denote its rank function by $\rank$ and its closure operator by $\cl$. A \emph{flat} is a set $F$ with $\cl(F)=F$. We use the following standard facts~\cite{Oxley}: (i) every maximal independent subset of a set $X$ spans $X$, and has size $\rank(X)$; (ii) if $I$ is independent and $x\notin I$, then $I+x$ is independent if and only if $x\notin\cl(I)$. A matroid is \emph{loopless} if every singleton is independent, i.e., if $\cl(\emptyset)=\emptyset$.

A \emph{matchoid} on a finite set $U$ is a tuple $\MM=({\cal M}_1,\ldots,{\cal M}_\ell)$ of matroids ${\cal M}_a=(E_a,{\cal I}_a)$ with $E_a\subseteq U$. We write $\rank_a$ and $\cl_a$ for the rank function and the closure operator of ${\cal M}_a$. A set $S\subseteq U$ is \emph{feasible} if $S\cap E_a\in{\cal I}_a$ for every $a\in[\ell]$. For $x\in U$, let $L(x)\coloneqq\{a\in[\ell]:x\in E_a\}$, and we assume that the lists $L(x)$ are given. The matchoid $\MM$ is a \emph{$t$-matchoid} if $|L(x)|\le t$ for every $x\in U$. For example, the common independent sets of $t$ matroids on $U$ form a $t$-matchoid, and the matchings of a graph form a $2$-matchoid with one matroid of rank one for every vertex.

\paragraph{Flats of a matchoid.} We call a set $F\subseteq U$ a \emph{flat} of $\MM$ if $F$ is a flat of some matroid ${\cal M}_a$, or $|F|\le1$. For a feasible set $B$, let
\[
K(B)\coloneqq B\cup\bigcup_{a\in[\ell]:\,B\cap E_a\neq\emptyset}\cl_a(B\cap E_a).
\]
In the following observation, we show that $K(B)$ consists of the elements that cannot be added to $B$.
\begin{observation}\label{obs:block}
Suppose that all matroids of $\MM$ are loopless, and let $B$ be a feasible set. Then, $K(B)$ is a union of at most $(t+1)|B|$ flats of $\MM$. Further, for every $x\in U$, we have $x\notin K(B)$ if and only if $x\notin B$ and $B+x$ is feasible.
\end{observation}
\begin{proof}
Every element of $B$ belongs to at most $t$ of the sets $E_a$, so at most $t|B|$ indices $a$ satisfy $B\cap E_a\neq\emptyset$. For each of them, $\cl_a(B\cap E_a)$ is a flat of ${\cal M}_a$. Further, $B$ is the union of $|B|$ sets of one element. This proves the first claim. For the second claim, let $x\notin B$. By fact (ii), $B+x$ is feasible if and only if $x\notin\cl_a(B\cap E_a)$ for every $a\in L(x)$. If $B\cap E_a=\emptyset$, then $\cl_a(B\cap E_a)=\emptyset$, since ${\cal M}_a$ is loopless. Further, $\cl_a(B\cap E_a)\subseteq E_a$ contains $x$ only if $a\in L(x)$. Thus, $B+x$ is feasible if and only if $x\notin K(B)$.
\end{proof}

\paragraph{Candidate sets.} Our algorithm uses the following sets of candidates.
\begin{definition}\label{def:rep}
Let $q\ge1$ be an integer, let $D\subseteq U$, and let $w:D\to\mathbb R$. A set $C\subseteq D$ is a \emph{$q$-candidate set} for $(D,w)$ if for every $x\in D$ and every union $W$ of at most $q$ flats of $\MM$ with $x\notin W$, some $y\in C\setminus W$ satisfies $w(y)\ge w(x)$.
\end{definition}
By \Cref{obs:block}, if $W$ is the union of the sets $K(B)$ for a few feasible sets $B$ and of a few further elements, then the elements outside $W$ are exactly the elements that can be added to each of these sets and are not among the further elements. Note that $C$ is computed without knowing $x$ or $W$. For a single matroid and $W=\cl(Y)$ for an independent set $Y$, \Cref{def:rep} gives the property of the weighted representative families of Fomin, Lokshtanov, Panolan and Saurabh~\cite{Fomin} for sets of one element.

\paragraph{Residual matchoids.} Let $A\subseteq U$ be feasible and let $s\ge1$. Let $U_A\coloneqq\{x\in U\setminus A:A+x\text{ is feasible}\}$. For every $a\in[\ell]$, we contract $A\cap E_a$ in ${\cal M}_a$, truncate the resulting matroid to rank $s$, and restrict it to $E_a\cap U_A$. We denote the resulting matchoid on $U_A$ by $\MM_{A,s}$. It is a $t$-matchoid, and each of its matroids is loopless and has rank at most $s$. Further, for any $S\subseteq U\setminus A$ of size at most $s$, the set $A\cup S$ is feasible if and only if $S\subseteq U_A$ and $S$ is feasible in $\MM_{A,s}$. These facts follow from the definitions of contraction and truncation~\cite{Oxley}. An independence query in a matroid of $\MM_{A,s}$ takes one query in the original matroid, and computing $U_A$ takes at most $tn$ queries.

\paragraph{Submodularity.} For a set function $g$ and an element $x$, let $g(x\mid S)\coloneqq g(S+x)-g(S)$. Recall that $g$ is submodular if and only if $g(x\mid S)\ge g(x\mid T)$ whenever $S\subseteq T$ and $x\notin T$. If $g$ is also monotone, then $g(x\mid S)\ge g(x\mid T)$ holds for all $S\subseteq T$ and all $x$, since $g(x\mid T)=0\le g(x\mid S)$ if $x\in T$. We use the following inequalities for random sets. Part (i) is due to Buchbinder, Feldman, Naor and Schwartz~\cite[Lemma~2.2]{BFNS14}, and part (ii) is due to Feige, Mirrokni and Vondr\'ak~\cite[Lemma~2.2]{FMV11}. We include a proof for completeness.
\begin{lemma}\label{lem:marginal}
Let $g$ be a nonnegative submodular function on a finite ground set $G$, and let $T\subseteq G$ be a random set. (i) If every element of $G$ belongs to $T$ with probability at most $p$, then $\E[g(T)]\ge(1-p)g(\emptyset)$. (ii) If every element of $G$ belongs to $T$ with probability exactly $p$, then $\E[g(T)]\ge p\cdot g(G)+(1-p)g(\emptyset)$.
\end{lemma}
\begin{proof}
If $G=\emptyset$, both bounds hold trivially. Otherwise, let $x_1,\ldots,x_m$ be the elements of $G$, ordered so that their inclusion probabilities satisfy $p_1\ge p_2\ge\ldots\ge p_m$. Let $S_0\coloneqq\emptyset$ and $S_i\coloneqq\{x_1,\ldots,x_i\}$. For every outcome, by submodularity,
\[
g(T)=g(\emptyset)+\sum_{i:x_i\in T}g(x_i\mid T\cap S_{i-1})\ge g(\emptyset)+\sum_{i:x_i\in T}g(x_i\mid S_{i-1}).
\]
Taking expectations, we obtain
\begin{align*}
\E[g(T)]&\ge g(\emptyset)+\sum_{i=1}^m p_i\big(g(S_i)-g(S_{i-1})\big)\\
&=(1-p_1)g(\emptyset)+\sum_{i=1}^{m-1}(p_i-p_{i+1})g(S_i)+p_m\, g(G).
\end{align*}
All coefficients on the right are nonnegative. Part (i) follows from $p_1\le p$ and nonnegativity of $g$. For part (ii), we have $p_1=p_m=p$, and the middle coefficients vanish.
\end{proof}

\section{Constructing candidate sets}\label{sec:rep}
In this section, we prove the following lemma, which we use to compute the candidate sets of our algorithm.
\begin{lemma}\label{lem:candidates}
Let $\MM$ be a $t$-matchoid on $n$ elements whose matroids are loopless and have rank at most $k\ge1$, and let $D$ be a subset of its ground set with weights $w:D\to\mathbb R$. For any integer $q\ge2$, there is a deterministic algorithm that computes a $q$-candidate set for $(D,w)$ of size at most $(dq+2)^{2d}$, where $d\coloneqq(t+1)k$. The algorithm uses $n\cdot 2^{\Oh(tk^2\log(tkq))}$ independence queries and other operations.
\end{lemma}
Throughout this section, the matroids of $\MM$ are loopless and have rank at most $k$, where $k\ge1$, we let $d\coloneqq(t+1)k$, and $q\ge2$ is an integer. First, we describe the algorithm and show that its output is a $q$-candidate set. Then, in \Cref{subsec:size}, we bound the size of the output, and in \Cref{subsec:implement}, we show how to implement the algorithm. Finally, in \Cref{subsec:extend}, we show how a candidate set provides an element that can be added to a random feasible set with high probability.

\subsection{The algorithm}
For $C\subseteq U$ and $x\in U\setminus C$, the procedure $\peel(C,x)$ starts with $Y\coloneqq C$. As long as $Y$ is nonempty and some flat $F$ of $\MM$ with $x\notin F$ contains at least $|Y|/q$ elements of $Y$, it replaces $Y$ by $Y\setminus F$. It returns true if $Y$ becomes empty, and false otherwise. We say that $x$ \emph{passes} against $C$ if $\peel(C,x)$ returns true. If several flats satisfy the condition, then \peel chooses any of them, and our arguments hold for every choice. Note that every element passes against $\emptyset$.

The procedure $\findcand(D,w)$, given in \Cref{alg:rep}, maintains the set $C$ of chosen elements and the set $P$ of \emph{eligible} elements, which have passed against every earlier version of $C$. In every iteration, it moves an eligible element of maximum weight to $C$ (line~\ref{lin:repmax}), and then keeps only the eligible elements that pass against the new set $C$ (line~\ref{lin:reptest}). An element that is no longer eligible is never tested again.
\begin{algorithm}[ht]
\caption{$\findcand(D,w)$}\label{alg:rep}
\begin{algorithmic}[1]
\Statex \textbf{Input:} a set $D\subseteq U$ with weights $w:D\to\mathbb R$, and the parameter $q$
\Statex \textbf{Output:} a $q$-candidate set for $(D,w)$
\State $C\gets\emptyset$ and $P\gets D$
\While{$P\neq\emptyset$}
\State $x\gets$ an element of $P$ of maximum weight\label{lin:repmax}
\State $C\gets C+x$
\State $P\gets\{y\in P-x:\peel(C,y)\text{ returns true}\}$\label{lin:reptest}
\EndWhile
\State \Return $C$
\Statex
\Procedure{Peel}{$C,x$}
\State $Y\gets C$
\While{$Y\neq\emptyset$ and some flat $F$ of $\MM$ with $x\notin F$ satisfies $|F\cap Y|\ge|Y|/q$}
\State $Y\gets Y\setminus F$
\EndWhile
\State \Return true if $Y=\emptyset$, and false otherwise
\EndProcedure
\end{algorithmic}
\end{algorithm}

In the following lemma, we show that the output satisfies \Cref{def:rep}.
\begin{lemma}\label{lem:correctrep}
The set returned by $\findcand(D,w)$ is a $q$-candidate set for $(D,w)$.
\end{lemma}
\begin{proof}
Let $C$ be the returned set, let $x\in D$, and let $W$ be the union of flats $F_1,\ldots,F_p$ of $\MM$ with $p\le q$ and $x\notin W$. If $x\in C$, then $y\coloneqq x$ satisfies the claim. Otherwise, note that $x$ is eligible initially, and that the procedure stops only when no element is eligible. Thus, $x$ is removed from $P$ in line~\ref{lin:reptest} of some iteration, since it does not pass against the set $C_x$ chosen up to this iteration. Every element of $C_x$ was chosen in line~\ref{lin:repmax} while $x$ was eligible, so it has weight at least $w(x)$.

Consider the set $Y$ when $\peel(C_x,x)$ returns false. Then, $Y\subseteq C_x$ is nonempty, and every flat $F$ of $\MM$ with $x\notin F$ satisfies $|F\cap Y|<|Y|/q$. Since $x\notin F_j$ for every $j\in[p]$, we obtain $|W\cap Y|\le\sum_{j=1}^p|F_j\cap Y|<p|Y|/q\le|Y|$ if $p\ge1$, and $W\cap Y=\emptyset$ if $p=0$. Hence, there is an element $y\in Y\setminus W$. Then, $y\in C\setminus W$ and $w(y)\ge w(x)$.
\end{proof}

\subsection{Bounding the size of the output}\label{subsec:size}
Let $c_1,\ldots,c_m$ be the elements of the output in the order in which they were chosen, and suppose that $m\ge2$. Let $\beta\coloneqq1+\lceil q\ln m\rceil$. In the following lemma, we show that the elements chosen before $c_r$ are covered by few flats that do not contain $c_r$. We call these flats the \emph{certificate} of $c_r$.
\begin{lemma}\label{lem:cert}
For every $r\in[m]$, there are at most $\beta$ flats of $\MM$ that do not contain $c_r$, and whose union contains $c_1,\ldots,c_{r-1}$.
\end{lemma}
\begin{proof}
For $r=1$, there is nothing to show. Let $r\ge2$. Since $c_r$ was eligible when it was chosen, it passed against $\{c_1,\ldots,c_{r-1}\}$ in line~\ref{lin:reptest} of the previous iteration. Let $F_1,\ldots,F_b$ be the flats removed in this call of \peel, let $Y_0\coloneqq\{c_1,\ldots,c_{r-1}\}$, and let $Y_j\coloneqq Y_{j-1}\setminus F_j$ for $j\in[b]$. Then, $Y_b=\emptyset$, no flat $F_j$ contains $c_r$, and $b\ge1$, since $Y_0\neq\emptyset$. Every removal satisfies $|F_j\cap Y_{j-1}|\ge|Y_{j-1}|/q$, so $|Y_j|\le(1-1/q)|Y_{j-1}|$. Thus, $|Y_j|\le(1-1/q)^j(r-1)<e^{-j/q}m$ for every $j$. Since $|Y_{b-1}|\ge1$, we obtain $e^{-(b-1)/q}m>1$, i.e., $b-1<q\ln m$, and hence $b\le\beta$. Since $Y_b=\emptyset$, the union of $F_1,\ldots,F_b$ contains $Y_0$.
\end{proof}
To bound $m$, we treat the sets of one element as flats of additional matroids. Let $\MM^+$ be the matchoid obtained from $\MM$ by adding, for every $x\in U$, the matroid on $\{x\}$ of rank one, and let ${\cal M}_1,\ldots,{\cal M}_{\ell+n}$ denote its matroids. Then, $\MM^+$ is a $(t+1)$-matchoid whose matroids are loopless and have rank at most $k$, and the flats of $\MM$ are exactly the flats of the matroids of $\MM^+$. For a nonempty set $S\subseteq U$, we define the \emph{potential}
\[
\Phi(S)\coloneqq d-\sum_{a\in[\ell+n]:\,S\subseteq E_a}\big(k+1-\rank_a(S)\big).
\]
In the following lemma, we show that the potential decreases when we restrict a set to a flat.
\begin{lemma}\label{lem:potential}
Let $S\subseteq U$ be nonempty. Then, (i) $0\le\Phi(S)\le d$, and (ii) if $F$ is a flat of $\MM$ such that $S'\coloneqq S\cap F$ is nonempty and different from $S$, then $\Phi(S')\le\Phi(S)-1$.
\end{lemma}
\begin{proof}
(i) Every element of $S$ belongs to at most $t+1$ of the sets $E_a$ with $a\in[\ell+n]$, so at most $t+1$ indices $a$ satisfy $S\subseteq E_a$. For each of them, $1\le\rank_a(S)\le k$, since $S$ is nonempty and ${\cal M}_a$ is loopless and has rank at most $k$. Thus, every term of the sum lies in $\{1,\ldots,k\}$, and the sum lies between $0$ and $(t+1)k=d$.

(ii) If $S\subseteq E_a$, then $S'\subseteq E_a$ and $\rank_a(S')\le\rank_a(S)$. Thus, every term of the sum for $S$ appears in the sum for $S'$, and it does not decrease. By the proof of (i), every other term of the sum for $S'$ is positive. Let $b\in[\ell+n]$ be such that $F$ is a flat of ${\cal M}_b$, and note that $S'\subseteq F\subseteq E_b$. If $S\not\subseteq E_b$, then the sum for $S'$ has an additional positive term for $b$. Otherwise, we claim that $\rank_b(S')<\rank_b(S)$. Let $I$ be a maximal independent subset of $S'$ in ${\cal M}_b$, and suppose for contradiction that $|I|=\rank_b(S')=\rank_b(S)$. Then, $I$ is also a maximal independent subset of $S$, so $S\subseteq\cl_b(I)$ by fact (i). Since $F$ is a flat that contains $I$, we have $\cl_b(I)\subseteq F$, and hence $S\subseteq F$, which contradicts $S'\neq S$. Thus, the term for $b$ increases by at least one. In both cases, $\Phi(S')\le\Phi(S)-1$.
\end{proof}
We now bound the size of the output.
\begin{lemma}\label{lem:size}
The set returned by $\findcand(D,w)$ has size at most $(dq+2)^{2d}$.
\end{lemma}
\begin{proof}
Let $m$ be the size of the output. If $m\le1$, there is nothing to show. Otherwise, let $c_1,\ldots,c_m$ and $\beta$ be as above. We show that every nonempty set $S\subseteq\{c_1,\ldots,c_m\}$ satisfies $|S|\le(\beta+1)^{\Phi(S)}$, by induction on $|S|$. If $|S|=1$, this holds by \Cref{lem:potential}(i). Suppose that $|S|\ge2$, and let $c_r$ be the element of $S$ with the largest index $r$. By \Cref{lem:cert}, there are flats $F_1,\ldots,F_b$ of $\MM$ with $b\le\beta$ that do not contain $c_r$, and whose union contains $S-c_r$. For every $j\in[b]$ with $S\cap F_j\neq\emptyset$, the set $S\cap F_j$ is different from $S$, since $c_r\notin F_j$. By \Cref{lem:potential}(ii) and the induction hypothesis, $|S\cap F_j|\le(\beta+1)^{\Phi(S)-1}$ for every such $j$. Since $S-c_r\neq\emptyset$, some such $j$ exists, so \Cref{lem:potential}(i) and (ii) give $\Phi(S)\ge1$. Therefore,
\[
|S|\le1+\sum_{j\in[b]:\,S\cap F_j\neq\emptyset}|S\cap F_j|\le1+\beta(\beta+1)^{\Phi(S)-1}\le(\beta+1)^{\Phi(S)}.
\]
For $S=\{c_1,\ldots,c_m\}$, \Cref{lem:potential}(i) gives $m\le(\beta+1)^d$. Let $u\coloneqq m^{1/d}$, so that $\ln m=d\ln u$. Since $\beta+1\le3+q\ln m$, we obtain $u\le3+dq\ln u\le3+dq\sqrt u$. Here, we use $\ln u\le\sqrt u$, which holds for all $u>0$, since the function $u\mapsto\sqrt u-\ln u$ attains its minimum $2-\ln4>0$ at $u=4$. Solving this quadratic inequality in $\sqrt u$, we obtain
\[
\sqrt u\le\frac{dq+\sqrt{d^2q^2+12}}{2}\le\frac{dq+(dq+4)}{2}=dq+2.
\]
Thus, $m=u^d\le(dq+2)^{2d}$.
\end{proof}

\subsection{Implementing the algorithm}\label{subsec:implement}
To implement \peel, it suffices to consider flats spanned by subsets of $Y$, as we show next.
\begin{lemma}\label{lem:generated}
Let $Y\subseteq U$ and $x\in U\setminus Y$, and let $F$ be a flat of $\MM$ with $x\notin F$ and $F\cap Y\neq\emptyset$. Then, there is a flat $F'$ of $\MM$ with $x\notin F'$ and $F'\cap Y=F\cap Y$ such that either $F'=\{y\}$ for some $y\in Y$, or $F'=\cl_a(I)$ for some $a\in[\ell]$ and some nonempty set $I\subseteq Y\cap E_a$ that is independent in ${\cal M}_a$.
\end{lemma}
\begin{proof}
If $|F|\le1$, then $F=\{y\}$ for some $y\in Y$, and we let $F'\coloneqq F$. Otherwise, $F$ is a flat of some matroid ${\cal M}_a$. Let $I$ be a maximal independent subset of $F\cap Y$ in ${\cal M}_a$, which is nonempty, since ${\cal M}_a$ is loopless. By fact (i), $F\cap Y\subseteq\cl_a(I)$, and $\cl_a(I)\subseteq F$, since $F$ is a flat that contains $I$. Thus, $F'\coloneqq\cl_a(I)$ satisfies $F'\cap Y=F\cap Y$ and $x\notin F'$.
\end{proof}

\begin{proof}[Proof of \Cref{lem:candidates}]
We run $\findcand(D,w)$. Correctness follows from \Cref{lem:correctrep}, and the size bound follows from \Cref{lem:size}. Let $m\le(dq+2)^{2d}$ be the size of the output. By \Cref{lem:generated}, every call $\peel(C,x)$ may consider only the flats $\{y\}$ for $y\in Y$, and the flats $\cl_a(I)$ for indices $a$ with $Y\cap E_a\neq\emptyset$ and nonempty independent sets $I\subseteq Y\cap E_a$ of size at most $k$. Since every element belongs to at most $t$ of the sets $E_a$, there are at most $|Y|+t|Y|(|Y|+1)^k\le((t+1)(m+1))^{k+1}$ such flats. For each of them, we test whether $I$ is independent using one query, and whether a given element $y$ belongs to $\cl_a(I)$ using one query, since by fact (ii), $y\in\cl_a(I)$ if and only if $y\in E_a$, and $y\in I$ or $I+y\notin{\cal I}_a$. Thus, checking the condition of the loop of \peel once takes at most $((t+1)(m+1))^{k+3}$ queries and other operations. Every removal removes at least one element, since $|Y|/q>0$, so every call of \peel checks this condition at most $m+1$ times. The procedure \findcand performs at most $m$ iterations, and each iteration calls \peel at most $n$ times. Since $\log((t+1)(m+1))=\Oh(d\log(dq))=\Oh(tk\log(tkq))$, the total number of queries and other operations is $n\cdot m\cdot((t+1)(m+1))^{k+4}=n\cdot2^{\Oh(tk^2\log(tkq))}$.
\end{proof}

\subsection{Extending a random feasible set}\label{subsec:extend}
In our algorithm, we need an element that can be added to a random feasible set with high probability, and that avoids a few given elements. We say that an element $y$ \emph{fails} for a set $B$ if $y\in B$ or $B+y$ is infeasible. In the following lemma, part (i) handles several feasible sets at the same time, and part (ii) derives the statement for a random feasible set by a counting argument.
\begin{lemma}\label{lem:extend}
Let $\nu\ge1$ and $h\ge0$ be integers with $q\ge d\nu+h$, let $D\subseteq U$ with weights $w:D\to\mathbb R$, and let $C$ be a $q$-candidate set for $(D,w)$. Let $x\in D$ and $X\subseteq U$ with $x\notin X$ and $|X|\le h$. Then, the following hold.
\begin{enumerate}
\item[(i)] Let $B_1,\ldots,B_\nu$ be feasible sets of size at most $k-1$ such that $x$ fails for none of them. Then, some $y\in C\setminus X$ with $w(y)\ge w(x)$ fails for none of $B_1,\ldots,B_\nu$.
\item[(ii)] Let $\delta\in(0,1)$ with $|C|(1-\delta)^\nu<1$, and let $B$ be a random feasible set of size at most $k-1$ with finite support such that $x$ does not fail for $B$ in any outcome. Then, some $y\in C\setminus X$ with $w(y)\ge w(x)$ fails for $B$ with probability at most $\delta$.
\end{enumerate}
\end{lemma}
\begin{proof}
(i) Let $W\coloneqq K(B_1)\cup\ldots\cup K(B_\nu)\cup X$. By \Cref{obs:block}, every set $K(B_j)$ is a union of at most $(t+1)(k-1)\le d$ flats of $\MM$. Every element of $X$ forms a flat of $\MM$. Thus, $W$ is a union of at most $d\nu+h\le q$ flats of $\MM$. By \Cref{obs:block}, $x\notin K(B_j)$ for every $j\in[\nu]$, and $x\notin X$, so $x\notin W$. Since $C$ is a $q$-candidate set, some $y\in C\setminus W$ satisfies $w(y)\ge w(x)$. Then, $y\notin X$, and by \Cref{obs:block}, $y$ fails for none of $B_1,\ldots,B_\nu$.

(ii) Let $C'$ be the set of elements $y\in C\setminus X$ with $w(y)\ge w(x)$, and suppose for contradiction that every $y\in C'$ fails for $B$ with probability more than $\delta$. We construct outcomes $B_1,\ldots,B_\nu$ of $B$ and sets $C'_0\supseteq C'_1\supseteq\ldots\supseteq C'_\nu$, where $C'_0\coloneqq C'$ and $C'_j$ is the set of elements of $C'_{j-1}$ that do not fail for $B_j$, such that $|C'_j|\le(1-\delta)|C'_{j-1}|$ for every $j\in[\nu]$. Let $j\in[\nu]$, and suppose that $B_1,\ldots,B_{j-1}$ have been constructed. If $C'_{j-1}=\emptyset$, then we let $B_j$ be any outcome of $B$. Otherwise, the expected number of elements of $C'_{j-1}$ that fail for $B$ is more than $\delta|C'_{j-1}|$. Hence, some outcome $B_j$ of $B$ has more than $\delta|C'_{j-1}|$ such elements, and $|C'_j|<(1-\delta)|C'_{j-1}|$. Thus, $|C'_\nu|\le(1-\delta)^\nu|C|<1$, i.e., every $y\in C\setminus X$ with $w(y)\ge w(x)$ fails for one of $B_1,\ldots,B_\nu$. Since $B_1,\ldots,B_\nu$ are feasible sets of size at most $k-1$ for which $x$ does not fail, this contradicts (i).
\end{proof}

\section{The approximation algorithm}\label{sec:alg}
In this section, we describe the algorithm of \Cref{thm:main}. We assume that $k\ge1$, since the case $k=0$ is immediate. Let
\[
\lambda\coloneqq\lceil4/\eps\rceil,\qquad \eta\coloneqq1/\lambda,\qquad \delta\coloneqq\frac{1}{4k\lambda^3},\qquad d\coloneqq(t+1)k,\qquad q\coloneqq\Big\lceil\frac{13d^2}{\delta}\ln\frac{d}{\delta}\Big\rceil.
\]
Note that $\lambda\ge5$, since $\eps<1$. Further, let $Q\coloneqq(dq+2)^{2d}$ be the size bound of \Cref{lem:candidates}, let $\nu\coloneqq\lceil(1+\ln Q)/\delta\rceil$, and let $h\coloneqq k\lambda+k+\lambda$. In the following lemma, we show that these parameters satisfy the hypotheses of \Cref{lem:extend}.
\begin{lemma}\label{lem:params}
We have $q\ge d\nu+h$ and $Q(1-\delta)^\nu<1$.
\end{lemma}
\begin{proof}
For the second claim, note that $Q(1-\delta)^\nu\le Q\cdot e^{-\delta\nu}\le Q\cdot e^{-1-\ln Q}=e^{-1}<1$. For the first claim, let $\theta\coloneqq d/\delta=4(t+1)k^2\lambda^3$. Since $t,k\ge1$ and $\lambda\ge5$, we have $\delta\le1/500$ and $d\ge2$. Thus, $\theta\ge1000$, $\ln \theta\ge6$ and $d=\delta \theta\le \theta/500$. Since $q\le13d\theta\ln \theta+1$ and $\ln \theta\le \theta$, we obtain
\[
dq+2\le13d^2\theta\ln \theta+d+2\le\frac{13\theta^4}{500^2}+\theta\le \theta^5,
\]
and hence $\ln Q=2d\ln(dq+2)\le10d\ln \theta$. Therefore, $\nu\le1+(1+10d\ln \theta)/\delta$, and $d\nu\le d+\theta+10d\theta\ln \theta$. Further, $h\le3k\lambda\le1/\delta\le \theta$ and $d\le \theta$. Thus,
\[
d\nu+h\le3\theta+10d\theta\ln \theta\le13d\theta\ln \theta\le q,
\]
where the second inequality uses $d\ln \theta\ge1$, and the last one uses $d\theta\ln \theta=(d^2/\delta)\ln(d/\delta)$.
\end{proof}

\paragraph{The reserve set.} Let $0$ denote the weight function that is zero on $U_\emptyset$. Before the search, the algorithm computes the \emph{reserve set} $C_0\coloneqq\findcand(U_\emptyset,0)$ in the residual matchoid $\MM_{\emptyset,k}$, with the parameter $q$. By \Cref{lem:candidates}, $C_0$ is a $q$-candidate set for $(U_\emptyset,0)$ of size at most $Q$, and we use it to complete the solution at the end of the search. Then, the algorithm guesses the elements of an optimal solution that belong to $C_0$.

\paragraph{Rows and cells.} Next, we describe the random sets maintained by the algorithm. Fix a feasible set $A\subseteq C_0$ with $|A|<k$, let $s\coloneqq k-|A|$, and let $g(S)\coloneqq f(A\cup S)$ for $S\subseteq U_A$. Note that $g$ is nonnegative and submodular. A \emph{state} is a table with $s$ \emph{rows} and $\lambda$ \emph{columns}. In the analysis, row $i$ corresponds to an element $o_i$ of an optimal solution, and column $j$ is filled in round $j$. The \emph{cell} $(i,j)$ in row $i$ and column $j$ holds an \emph{entry} $\Gamma[i,j]\in U_A\cup\{\bot\}$, where $\bot$ is a symbol outside $U_A$ denoting an empty cell. We identify a state with its entries $\Gamma=(\Gamma[i,j])_{i\in[s],\,j\in[\lambda]}$. Let $J_1,\ldots,J_s$ be independent random variables, each uniform on $[\lambda]$, where $J_i$ is the column of the cell picked in row $i$. The \emph{random solution} of the state is
\[
R\coloneqq\{Y_i: i\in[s],\ Y_i\neq\bot\},\qquad\text{where }Y_i\coloneqq\Gamma[i,J_i].
\]
For $i\in[s]$, let $R_{-i}\coloneqq\{Y_a:a\in[s]-i,\ Y_a\neq\bot\}$. Initially, every cell is empty, and $R=\emptyset$. An \emph{update} of row $i$ in round $j$ either writes an element of $U_A\setminus C_0$ in cell $(i,j)$, or leaves this cell empty, in which case it keeps the entry $\bot$ in all later states. The algorithm performs $\lambda$ rounds. In round $j$, it updates the rows $1,\ldots,s$, in this order.

\paragraph{The procedure.} The procedure $\search(A)$ is given in \Cref{alg:search}. The algorithm computes $C_0$, calls $\search(A)$ for every feasible set $A\subseteq C_0$ with $|A|\le k$, and returns a set of maximum value among the returned sets. The matchoid $\MM$, the function $f$, the integer $k$, the parameters $\lambda$ and $q$, and the reserve set $C_0$ are fixed throughout. Every call returns either a feasible set of size $k$ containing $A$ or failure. We treat failure as a set of value $-\infty$, and the maximum of an empty family as failure.
\begin{algorithm}[t]
\caption{$\search(A)$}\label{alg:search}
\begin{algorithmic}[1]
\Statex \textbf{Input:} a feasible set $A\subseteq C_0$ with $|A|\le k$
\Statex \textbf{Output:} a feasible set of size $k$ containing $A$, or failure
\If{$|A|=k$}\label{lin:base}
\State \Return $A$
\EndIf
\State $s\gets k-|A|$
\State compute the residual matchoid $\MM_{A,s}$ on $U_A$, and let $g(S)\coloneqq f(A\cup S)$ for $S\subseteq U_A$\label{lin:residual}
\State \Return $\fillproc(\Gamma^0,1,1)$, where $\Gamma^0[i,j]\coloneqq\bot$ for all $i\in[s]$ and $j\in[\lambda]$\label{lin:start}
\Statex
\Procedure{Fill}{$\Gamma,i,j$}\Comment{the next update is of row $i$ in round $j$}
\If{$j>\lambda$}\label{lin:leaf}
\State \Return a feasible set $A\cup R\cup T$ of size $k$ and maximum value, where $R$ is an outcome of the random solution and $T\subseteq C_0\setminus A$ with $|T|=k-|A|-|R|$, or failure if no such set exists\label{lin:complete}
\EndIf
\State $D_i\gets$ the set of elements of $U_A\setminus C_0$ that are not an entry of a row other than $i$\label{lin:domain}
\State $w(x)\gets\E[g(x\mid R_{-i})]$ for every $x\in U_A$\label{lin:weights}
\State $C\gets\findcand(D_i,w)$, computed in $\MM_{A,s}$ with the parameter $q$\label{lin:cand}
\State $(i',j')\gets(i+1,j)$ if $i<s$, and $(i',j')\gets(1,j+1)$ otherwise
\For{each $y\in C$}
\State $\Gamma'\gets\Gamma$, and then $\Gamma'[i,j]\gets y$
\State $S_y\gets\fillproc(\Gamma',i',j')$\label{lin:ins}
\EndFor
\State $S_\bot\gets\fillproc(\Gamma,i',j')$\Comment{blank branch}\label{lin:blank}
\State \Return a set of maximum value among $S_\bot$ and the sets $S_y$ for $y\in C$\label{lin:best}
\EndProcedure
\end{algorithmic}
\end{algorithm}

In line~\ref{lin:base}, if $|A|=k$, then we return $A$. Otherwise, we let $s\coloneqq k-|A|$, and in line~\ref{lin:residual}, we construct the residual matchoid $\MM_{A,s}$. In line~\ref{lin:start}, we call \fillproc on the state in which all cells are empty. The procedure \fillproc uses $A$, $s$, $g$ and $\MM_{A,s}$ from the enclosing call. It receives a state $\Gamma$ in which the updates before the update of row $i$ in round $j$ have been performed, and the random sets $R$ and $R_{-i}$ are taken with respect to $\Gamma$. If all $\lambda$ rounds are complete (line~\ref{lin:leaf}), then we enumerate all $\lambda^s$ outcomes of $(J_1,\ldots,J_s)$, and for every outcome, all sets $T\subseteq C_0\setminus A$ of size $k-|A|-|R|$. In line~\ref{lin:complete}, we return a set $A\cup R\cup T$ of maximum value among those that are feasible and have size exactly $k$.

Otherwise, in line~\ref{lin:domain}, we let $D_i$ be the set of elements of $U_A\setminus C_0$ that are not an entry of any row other than $i$. In particular, an entry of row $i$ may be written again in another cell of row $i$, whereas no element is an entry of two different rows. In line~\ref{lin:weights}, we compute the weight $w(x)$, which is the expected marginal value of $x$ with respect to the elements of the other rows. In line~\ref{lin:cand}, we compute the candidate set $C$ using \Cref{alg:rep} with the parameter $q$. For each candidate $y\in C$, we explore the branch that writes $y$ in cell $(i,j)$ and proceeds to the next update (line~\ref{lin:ins}). Further, we explore the \emph{blank branch}, which leaves cell $(i,j)$ empty (line~\ref{lin:blank}). Finally, in line~\ref{lin:best}, we return a set of maximum value found by these branches. In particular, the call returns failure if no branch finds a feasible set of size $k$. This completes the description of the algorithm.

The calls of \fillproc in lines~\ref{lin:start}, \ref{lin:ins} and~\ref{lin:blank} of a call $\search(A)$ form a tree, whose root is the call in line~\ref{lin:start}. A \emph{branch} of $\search(A)$ is a path in this tree that starts at the root. Each edge of a branch is an update, and a branch \emph{completes} all $s\lambda$ updates if it ends at a call with $j>\lambda$.

\paragraph{Exact evaluation.} The algorithm is deterministic. The random variables $J_1,\ldots,J_s$ define finite averages, and the algorithm computes them exactly. Since $R_{-i}$ is determined by $(J_a)_{a\neq i}$, each weight is an average over $\lambda^{s-1}$ outcomes, and is computed using at most $2\lambda^{s-1}$ value queries.

\section{Analysis of the approximation algorithm}\label{sec:analysis}
In this section, we prove \Cref{thm:main}. Suppose that a feasible set of size $k$ exists, let $\OPT$ denote the maximum value of such a set, and fix a feasible set $S^\star$ of size $k$ with $f(S^\star)=\OPT$. Let $A\coloneqq S^\star\cap C_0$. If $|A|=k$, then $S^\star=A$, and the call $\search(A)$ returns $S^\star$. Henceforth, we assume that $|A|<k$, and we consider the call $\search(A)$. Let $s\coloneqq k-|A|$, and let $O\coloneqq S^\star\setminus A=\{o_1,\ldots,o_s\}$. Since $A\cup O$ is feasible, we have $O\subseteq U_A\setminus C_0$, the set $O$ is feasible in $\MM_{A,s}$, and $g(O)=\OPT$. Feasibility refers to $\MM_{A,s}$, unless stated otherwise.

First, in \Cref{subsec:shadow}, we define the shadow solution, and in \Cref{subsec:branch}, we choose a good branch of $\search(A)$. Then, we bound the expected value of its random solution in \Cref{subsec:expected}, and the value of every outcome in \Cref{subsec:outcome}. Finally, in \Cref{subsec:complete}, we complete an outcome using the reserve set, and we prove \Cref{thm:main} in \Cref{subsec:proofmain}. In short, the candidate sets give a good branch (\Cref{lem:branch}), along which the expected value grows as in continuous greedy (\Cref{lem:progress}), the shadow solution stays feasible with high probability (\Cref{cor:feasible}), no outcome has a much larger value than the expectation (\Cref{lem:outcome}), and the reserve set completes a feasible outcome to size $k$ (\Cref{lem:complete}).

\paragraph{The coupling.} All states along a branch use the same random variables $J_1,\ldots,J_s$. Since entries are never overwritten, an element that belongs to the random solution at some point of a branch belongs to it at every later point of the branch. We denote by $R_j$ the random solution at the end of round $j$, so that $R_0=\emptyset$. Let $V_j\coloneqq\E[g(R_j)]$.

The following observation computes the effect of a single update.
\begin{observation}\label{obs:increase}
Consider an update of row $i$ in round $j$ that writes an element $y$ which is not an entry of any other row. Then, the update increases $\E[g(R)]$ by exactly $\eta\cdot w(y)$.
\end{observation}
\begin{proof}
The random solution changes only if $J_i=j$. On this event, it changes from $R_{-i}$ to $R_{-i}+y$, and $y\notin R_{-i}$. Since $R_{-i}$ is a function of $(J_a)_{a\neq i}$, it is independent of $J_i$. Thus, the increase is $\Pr[J_i=j]\cdot\E[g(y\mid R_{-i})]=\eta\cdot w(y)$.
\end{proof}

\subsection{The shadow solution}\label{subsec:shadow}
The following random set is used only in the analysis. For $i\in[s]$, let $H_i\coloneqq Y_i$ if $Y_i\neq\bot$, and $H_i\coloneqq o_i$ otherwise. The \emph{shadow solution} is $H\coloneqq\{H_1,\ldots,H_s\}$. Initially, $H=O$. Thus, after the last update, $H$ consists of the elements of $R$ and the elements $o_i$ with $Y_i=\bot$. We will use the following invariant on states.
\begin{enumerate}
\item[(I)] For every $a\in[s]$, every nonempty entry of row $a$ is either $o_a$ or an element outside $O$. Further, every element outside $O$ is an entry of at most one cell.
\end{enumerate}
If (I) holds, then $H_1,\ldots,H_s$ are distinct, since $H_a$ is either $o_a$ or an entry of row $a$. Consider an update of row $i$ in round $j$, and let $B\coloneqq\{H_a:a\in[s]-i\}$ with respect to the state just before the update. Let $B_{i,j}\coloneqq B$ if $B+o_i$ is feasible, and $B_{i,j}\coloneqq\emptyset$ otherwise. Recall that an element $y$ fails for a set $B'$ if $y\in B'$ or $B'+y$ is infeasible, and let $\varphi_{i,j}(y)$ denote the probability that $y$ fails for $B_{i,j}$. In the following lemma, we show that $B_{i,j}$ is a valid input for \Cref{lem:extend}(ii), and that $\varphi_{i,j}$ controls the probability that the shadow solution becomes infeasible.
\begin{lemma}\label{lem:shadow}
Suppose that the state before an update of row $i$ in round $j$ satisfies (I). Then, the following hold.
\begin{enumerate}
\item[(i)] The random set $B_{i,j}$ is feasible and has size at most $s-1$, and $o_i$ does not fail for $B_{i,j}$ in any outcome.
\item[(ii)] If the update leaves the cell empty, or writes an element $y$ with $\varphi_{i,j}(y)\le\delta$ such that the resulting state satisfies (I), then the probability that $H$ is feasible before the update and infeasible after it is at most $\eta\delta$.
\end{enumerate}
\end{lemma}
\begin{proof}
(i) If $B+o_i$ is feasible, then $B_{i,j}=B$ is feasible, $|B|\le s-1$, and $o_i\notin B$ by (I). Otherwise, $B_{i,j}=\emptyset$, and $\{o_i\}$ is feasible, since the matroids of $\MM_{A,s}$ are loopless.

(ii) If the update leaves the cell empty, then $H$ does not change. Otherwise, the update changes $H$ only if $J_i=j$. On this event, cell $J_i$ of row $i$ was empty before the update, so $H$ changes from $B+o_i$ to $B+y$, where $B$ is the same set before and after the update. If $y=o_i$, then $H$ does not change. Otherwise, $y\notin O$ by (I), and $y\notin B$, since $y$ is not an entry of another row. Thus, if $B+o_i$ is feasible and $B+y$ is infeasible, then $B_{i,j}=B$, and $y$ fails for $B_{i,j}$. Note that $B_{i,j}$ is a function of $(J_a)_{a\neq i}$, and hence independent of $J_i$. Therefore, the probability of the event in (ii) is at most $\Pr[J_i=j]\cdot\varphi_{i,j}(y)\le\eta\delta$.
\end{proof}
By a union bound over all updates of a branch, we obtain the following.
\begin{corollary}\label{cor:feasible}
Consider a branch that completes all $s\lambda$ updates such that every state satisfies (I), and every update of row $i$ in round $j$ that writes an element $y$ satisfies $\varphi_{i,j}(y)\le\delta$. Then, the final shadow solution $H$ is infeasible with probability at most $s\delta$.
\end{corollary}
\begin{proof}
Initially, $H=O$ is feasible. If the final shadow solution is infeasible, then there is a first update after which $H$ is infeasible. By \Cref{lem:shadow} and a union bound over the $s\lambda$ updates, this happens with probability at most $s\lambda\cdot\eta\delta=s\delta$.
\end{proof}

\subsection{The good branch}\label{subsec:branch}
Next, we choose a branch of $\search(A)$, using \Cref{lem:extend}. Let $w_{i,j}$ denote the weights at the update of row $i$ in round $j$. In the following lemma, a cell is left empty exactly when the corresponding element of $O$ has negative weight.
\begin{lemma}\label{lem:branch}
The call $\search(A)$ has a branch completing all $s\lambda$ updates such that every state satisfies (I), and the update of row $i$ in round $j$ does the following.
\begin{enumerate}
\item[(i)] If $w_{i,j}(o_i)<0$, then it leaves cell $(i,j)$ empty.
\item[(ii)] Otherwise, it writes an element $y$ with $w_{i,j}(y)\ge w_{i,j}(o_i)$ and $\varphi_{i,j}(y)\le\delta$, where either $y=o_i$, or $y\notin O$ and $y$ is not an entry of any cell before the update.
\end{enumerate}
\end{lemma}
\begin{proof}
Suppose that we have followed such a branch up to the update of row $i$ in round $j$. If $w_{i,j}(o_i)<0$, then we follow the blank branch, and (I) still holds. Otherwise, note that $o_i\in D_i$, since $o_i\notin C_0$, and $o_i$ is not an entry of another row by (I). By \Cref{lem:shadow}(i), $B_{i,j}$ is a random feasible set of size at most $s-1\le k-1$, and $o_i$ does not fail for it in any outcome. Let $X$ consist of the elements of $O-o_i$ and the entries of row $i$ outside $O$. Then, $o_i\notin X$ and $|X|\le(s-1)+(j-1)\le h$. The matroids of $\MM_{A,s}$ are loopless and have rank at most $s\le k$. By \Cref{lem:candidates}, $C$ is a $q$-candidate set for $(D_i,w_{i,j})$ in $\MM_{A,s}$ of size at most $Q$, so $|C|(1-\delta)^\nu<1$ by \Cref{lem:params}. By \Cref{lem:extend}(ii) and \Cref{lem:params}, there is an element $y\in C\setminus X$ with $w_{i,j}(y)\ge w_{i,j}(o_i)$ and $\varphi_{i,j}(y)\le\delta$. Since $y\in D_i\setminus X$, either $y=o_i$, or $y\notin O$ and $y$ is neither an entry of row $i$ nor of another row. We follow the branch of $y$, and (I) holds after the update.
\end{proof}
Henceforth, we fix the branch given by \Cref{lem:branch}. Note that $o_i$ may be an entry of several cells of row $i$, whereas every element outside $O$ is an entry of at most one cell.

\subsection{The expected objective value}\label{subsec:expected}
In the following lemma, we show that the random solution has a large expected value, although it may contain elements of $O$. The proof follows the analysis of the continuous greedy algorithm~\cite{Calinescu}.
\begin{lemma}\label{lem:progress}
We have $V_\lambda\ge(1-1/e-1/(2\lambda))(1-\eta)\cdot g(O)$.
\end{lemma}
\begin{proof}
Fix a round $j$. For $i\in[s]$, let $p_{i,j}\coloneqq\Pr[o_i\in R_j]$, and let $R'_{-i}$ denote the set $R_{-i}$ just before the update of row $i$ in round $j$. By (I), $o_i$ is an entry only of row $i$. Thus, the event $o_i\in R_j$ is a function of $J_i$, whereas $R'_{-i}$ is a function of $(J_a)_{a\neq i}$.

Let $\Delta_i$ denote the increase of $\E[g(R)]$ caused by the update of row $i$ in round $j$. We claim that $\Delta_i\ge\eta(1-p_{i,j})w_{i,j}(o_i)$. If the update leaves the cell empty, then $R$ does not change, and $w_{i,j}(o_i)<0$, so $\Delta_i=0\ge\eta(1-p_{i,j})w_{i,j}(o_i)$. Otherwise, it writes an element $y$ that is not an entry of another row by (I). By \Cref{obs:increase}, $\Delta_i=\eta\cdot w_{i,j}(y)$, and since $w_{i,j}(y)\ge w_{i,j}(o_i)\ge0$, we obtain $\Delta_i\ge\eta(1-p_{i,j})w_{i,j}(o_i)$.

For every outcome, we have
\[
g(O\cup R_j)-g(R_j)=\sum_{i=1}^s g\big(o_i\mid R_j\cup\{o_1,\ldots,o_{i-1}\}\big).
\]
If $o_i\in R_j$, then the $i$-th term is zero. Otherwise, $R'_{-i}\subseteq R_j$ by the coupling, and $o_i\notin R_j\cup\{o_1,\ldots,o_{i-1}\}$, so the $i$-th term is at most $g(o_i\mid R'_{-i})$ by submodularity. By the independence above, the expectation of the $i$-th term is at most $(1-p_{i,j})w_{i,j}(o_i)$. Summing over $i$ and using the claim, we obtain
\begin{equation}\label{eqn:progress}
\lambda(V_j-V_{j-1})=\lambda\sum_{i=1}^s\Delta_i\ge\sum_{i=1}^s(1-p_{i,j})\,w_{i,j}(o_i)\ge\E[g(O\cup R_j)]-V_j.
\end{equation}
By (I), every element of $U_A\setminus O$ belongs to $R_j$ with probability at most $\eta$. By \Cref{lem:marginal}(i), applied to the function $S\mapsto g(O\cup S)$ on $U_A\setminus O$, we have $\E[g(O\cup R_j)]\ge(1-\eta)g(O)$.

Let $L\coloneqq(1-\eta)g(O)$. Then, \eqref{eqn:progress} gives $(\lambda+1)V_j\ge L+\lambda V_{j-1}$, i.e., $L-V_j\le\frac{\lambda}{\lambda+1}(L-V_{j-1})$, for every $j\in[\lambda]$. Since $V_0=g(\emptyset)\ge0$, iterating this inequality gives $L-V_\lambda\le(1+1/\lambda)^{-\lambda}L$. Since $\ln(1+x)\ge x-x^2/2$ for $x\ge0$, we have $\lambda\ln(1+1/\lambda)\ge1-1/(2\lambda)$, and hence
\[
(1+1/\lambda)^{-\lambda}\le e^{-1+1/(2\lambda)}\le e^{-1}+\frac{1}{2\lambda},
\]
where the last inequality follows from the mean value theorem, since the derivative of $u\mapsto e^{-1+u}$ is at most one for $u\le1$. Thus, $V_\lambda\ge(1-1/e-1/(2\lambda))L$.
\end{proof}

\subsection{The value of a single outcome}\label{subsec:outcome}
\Cref{cor:feasible} bounds the probability that the final shadow solution is infeasible, but an infeasible outcome might have a large value. In the following lemma, we bound the value of every outcome in terms of $\E[g(R)]$. Since $o_i$ may be an entry of several cells of row $i$, the proof uses an additional random bit for every row.
\begin{lemma}\label{lem:outcome}
Let $\Gamma$ be the final state of the branch, let $j_1,\ldots,j_s\in[\lambda]$, and let $P\coloneqq\{\Gamma[i,j_i]:i\in[s],\ \Gamma[i,j_i]\neq\bot\}$. Then, $g(P)\le4\lambda^2\,\E[g(R)]$.
\end{lemma}
\begin{proof}
We say that row $i$ is \emph{constant} if all its cells hold the same element of $U_A$. Let $P_0$ be the set of entries of the constant rows, and note that $P_0\subseteq P$. Let $\xi_1,\ldots,\xi_s$ be independent random bits, independent of $J_1,\ldots,J_s$, each equal to one with probability $1/2$. Row $i$ is \emph{marked} if $J_i=j_i$ and $\xi_i=1$, which happens with probability $\eta/2$. Let $Z$ be the set of marked rows, and let $P'\coloneqq P_0\cup\{\Gamma[i,j_i]:i\in Z,\ \Gamma[i,j_i]\neq\bot\}$. Every element of $P_0$ belongs to $R$ in every outcome, and $Y_i=\Gamma[i,j_i]$ for every $i\in Z$. Thus, $P'\subseteq R$.

We first compare $P'$ with $P$. By (I), no element is an entry of two different rows. Thus, every element of $P\setminus P_0$ equals $\Gamma[i,j_i]$ for exactly one row $i$, and this row is not constant. Such an element belongs to $P'$ if and only if $i\in Z$, i.e., with probability exactly $\eta/2$. By \Cref{lem:marginal}(ii), applied to the function $S\mapsto g(P_0\cup S)$ on $P\setminus P_0$, we obtain $\E[g(P')]\ge(\eta/2)\,g(P)$.

Next, we compare $R$ with $P'$. Consider an arbitrary outcome of $Z$, which determines $P'$. Since the pairs $(J_a,\xi_a)$ for $a\in[s]$ are independent, we have $J_i=j_i$ for every $i\in Z$, and for every $i\notin Z$ and $j\in[\lambda]$,
\[
\Pr[J_i=j\mid Z]\le\frac{\Pr[J_i=j]}{\Pr[i\notin Z]}=\frac{\eta}{1-\eta/2}.
\]
Let $x\in U_A\setminus P'$. By (I), $x$ is an entry of at most one row $i$, and $x\in R$ only if $Y_i=x$. If $i\in Z$ or row $i$ is constant, then $Y_i\in P'\cup\{\bot\}$, so $x\notin R$. Otherwise, row $i$ is not constant, so at most $\lambda-1$ of its cells hold $x$. Therefore,
\[
\Pr[x\in R\mid Z]\le\frac{(\lambda-1)\eta}{1-\eta/2}=\frac{1-\eta}{1-\eta/2}\le1-\frac\eta2,
\]
where the last inequality follows from $(1-\eta/2)^2\ge1-\eta$. Since $P'\subseteq R$, \Cref{lem:marginal}(i), applied to the function $S\mapsto g(P'\cup S)$ on $U_A\setminus P'$ and the random set $R\setminus P'$, gives $\E[g(R)\mid Z]\ge(\eta/2)\,g(P')$. Taking expectations, we obtain $\E[g(R)]\ge(\eta/2)\E[g(P')]\ge(\eta/2)^2g(P)$, which proves the claim.
\end{proof}

\subsection{Completing the solution}\label{subsec:complete}
At the end of the branch, a row $i$ with $Y_i=\bot$ contributes no element to $R$, whereas it contributes $o_i$ to $H$. In the following lemma, we replace these elements of $H$ by elements of the reserve set. Recall that $C_0$ is a $q$-candidate set for $(U_\emptyset,0)$ in $\MM_{\emptyset,k}$.
\begin{lemma}\label{lem:complete}
Consider an outcome of $(J_1,\ldots,J_s)$ in which the final shadow solution $H$ is feasible, and let $R$ be the final random solution in this outcome. Then, there is a set $T\subseteq C_0\setminus A$ such that $A\cup R\cup T$ is a feasible set of size $k$ in $\MM$ and $f(A\cup R\cup T)\ge(1-\eta)\,g(R)$.
\end{lemma}
\begin{proof}
Let $I_\bot\coloneqq\{i\in[s]:Y_i=\bot\}$, let $b\coloneqq|I_\bot|$, and let $i_1,\ldots,i_b$ be the elements of $I_\bot$. By (I), the elements $H_1,\ldots,H_s$ are distinct, and $H$ is the disjoint union of $R$ and $\{o_i:i\in I_\bot\}$. Since $H$ is feasible in $\MM_{A,s}$ and $|H|=s$, the set $A\cup H$ is feasible in $\MM$ and has size $k$. Note that $R$ and $O$ are disjoint from $C_0$.

Let $r\in[\lambda]$, and suppose that pairwise disjoint sets $T^1,\ldots,T^{r-1}\subseteq C_0\setminus A$ have been constructed. We construct elements $y_1,\ldots,y_b$ one at a time, such that for every $p\in\{0,\ldots,b\}$, the set
\[
X_p\coloneqq\big(A\cup H\setminus\{o_{i_1},\ldots,o_{i_p}\}\big)\cup\{y_1,\ldots,y_p\}
\]
is feasible in $\MM$ and has size $k$. For $p=0$, this holds. Let $p\in[b]$, suppose that $y_1,\ldots,y_{p-1}$ have been constructed, and let $X'\coloneqq X_{p-1}-o_{i_p}$. Then, $X'$ and $X'+o_{i_p}$ are feasible sets of size at most $k$ in $\MM$, and hence in $\MM_{\emptyset,k}$, and $|X'|=k-1$. Thus, $o_{i_p}$ does not fail for $X'$ in $\MM_{\emptyset,k}$. Let $X\coloneqq T^1\cup\ldots\cup T^{r-1}$. Then, $X\subseteq C_0$ and $|X|\le(\lambda-1)k\le h$. Further, $o_{i_p}\in U_\emptyset\setminus X$, since $o_{i_p}\notin C_0$. By \Cref{lem:params}, we have $q\ge d+h$. Thus, by \Cref{lem:extend}(i) with $\nu\coloneqq1$ and $B_1\coloneqq X'$, applied in $\MM_{\emptyset,k}$, there is an element $y_p\in C_0\setminus X$ that does not fail for $X'$. Then, $y_p\notin X'$, and the set $X_p=X'+y_p$ is feasible in $\MM_{\emptyset,k}$, and hence in $\MM$, and it has size $k$. Since $A\subseteq X'$, we have $y_p\notin A\cup T^1\cup\ldots\cup T^{r-1}$.

Let $T^r\coloneqq\{y_1,\ldots,y_b\}$. Then, $X_b=A\cup R\cup T^r$ is feasible in $\MM$ and has size $k$, and $T^r\subseteq C_0\setminus A$ is disjoint from $T^1,\ldots,T^{r-1}$. Now let $r$ be uniformly random in $[\lambda]$. Since $T^1,\ldots,T^\lambda$ are pairwise disjoint, every element of $C_0\setminus A$ belongs to $T^r$ with probability at most $\eta$. By \Cref{lem:marginal}(i), applied to the function $S\mapsto f(A\cup R\cup S)$ on $C_0\setminus A$, we obtain $\E[f(A\cup R\cup T^r)]\ge(1-\eta)f(A\cup R)=(1-\eta)g(R)$. Hence, some $r\in[\lambda]$ satisfies $f(A\cup R\cup T^r)\ge(1-\eta)g(R)$, and $T\coloneqq T^r$ satisfies the claim.
\end{proof}

\subsection{Proof of the main theorem}\label{subsec:proofmain}
We now combine the lemmas of this section.
\begin{proof}[Proof of \Cref{thm:main}]
Every set returned in line~\ref{lin:complete} is feasible and has size exactly $k$. Thus, if no feasible set of size $k$ exists, then the algorithm reports failure. Otherwise, let $S^\star$, $A$ and $O$ be as above. If $|A|=k$, then the algorithm returns a set of value at least $f(S^\star)=\OPT$. Otherwise, consider the branch of $\search(A)$ fixed in \Cref{subsec:branch}, and let $R$ and $H$ be its final random solution and final shadow solution. Every state of this branch satisfies (I), and every update that writes an element $y$ satisfies $\varphi_{i,j}(y)\le\delta$. Let ${\cal E}$ denote the event that $H$ is feasible. By \Cref{cor:feasible}, $\Pr[\overline{\cal E}]\le s\delta\le1/(4\lambda^3)$. Every outcome of $R$ is a set $P$ as in \Cref{lem:outcome}, so $g(R)\le4\lambda^2V_\lambda$ for every outcome. Thus,
\[
\E[g(R)\cdot\mathbf1_{\cal E}]\ge V_\lambda-4\lambda^2V_\lambda\cdot\Pr[\overline{\cal E}]\ge(1-\eta)V_\lambda.
\]
Since $\Pr[{\cal E}]>0$ and $g\ge0$, some outcome in ${\cal E}$ satisfies $g(R)\ge\E[g(R)\mid{\cal E}]\ge\E[g(R)\cdot\mathbf1_{\cal E}]\ge(1-\eta)V_\lambda$. By \Cref{lem:complete}, there is a set $T\subseteq C_0\setminus A$ such that $A\cup R\cup T$ is a feasible set of size $k$ with $f(A\cup R\cup T)\ge(1-\eta)g(R)$, and line~\ref{lin:complete} considers this set. By \Cref{lem:progress}, its value is at least $\rho\cdot\OPT$, where
\[
\rho\coloneqq(1-\eta)^3\Big(1-\frac1e-\frac{1}{2\lambda}\Big)\ge(1-3\eta)\Big(1-\frac1e-\frac{\eta}{2}\Big)\ge1-\frac1e-\frac{7\eta}{2}\ge1-\frac1e-\eps.
\]
Here, the first inequality uses $(1-\eta)^3\ge1-3\eta$, the second uses $0\le1-1/e-\eta/2\le1$, and the last uses $\lambda\ge4/\eps$.

\paragraph*{Running time.} Let $\theta\coloneqq d/\delta=4(t+1)k^2\lambda^3$. By the proof of \Cref{lem:params}, we have $dq+2\le \theta^5$, so $\log Q=2d\log(dq+2)=\Oh(tk\log(tk\lambda))$ and $\log(tkq)=\Oh(\log(tk\lambda))$. By \Cref{lem:candidates}, the reserve set has size at most $Q$, and it is computed using $n\cdot2^{\Oh(tk^2\log(tk\lambda))}$ queries and other operations. Thus, the algorithm makes at most $(Q+1)^k=2^{\Oh(tk^2\log(tk\lambda))}$ calls $\search(A)$. Consider one such call. By \Cref{lem:candidates}, every candidate set has size at most $Q$, so every node of the search tree has at most $Q+1$ children. Every root-to-leaf path performs exactly $s\lambda\le k\lambda$ updates, so the search tree has at most $2(Q+1)^{k\lambda}$ nodes. We compute the residual matchoid using $tn$ queries. At each node, we compute the weights using at most $2n\lambda^{k-1}$ value queries, and the candidate set using $n\cdot2^{\Oh(tk^2\log(tk\lambda))}$ queries and other operations by \Cref{lem:candidates}. At a leaf, we test at most $\lambda^k(Q+1)^k$ sets, each using $\Oh(tk)$ queries. Therefore, the total running time is $n\cdot2^{\Oh(tk^2\lambda\log(tk\lambda))}$. Substituting $\lambda\le4/\eps+1\le5/\eps$ proves the theorem.
\end{proof}

\section{Applications}\label{sec:applications}
In this section, we derive consequences of \Cref{thm:main}. In \Cref{sec:knapsack}, we extend our algorithm to knapsack constraints. {\sc Maximum $k$-Coverage} is the special case of a monotone objective under a single uniform matroid, and achieving the ratio $1-1/e+\eps$ for it is {\sf W[1]}-hard under the Parameterized Inapproximability Hypothesis (PIH)~\cite{LRSZ20} by the reduction of Cohen-Addad, Gupta, Kumar, Lee and Li~\cite{CGKLL19} (see also~\cite{KLM25}). Thus, under PIH, the ratio $1-1/e-\eps$ is tight in every application below whose objective contains coverage. We focus on settings with exact sizes, nonmonotone objectives, or at least two matroids, since for a monotone objective over the independent sets of one matroid, the ratio $1-1/e$ is achieved in polynomial time~\cite{Calinescu}.

\subsection{Knapsack constraints}\label{sec:knapsack}
In this subsection, we sketch extensions of our algorithm to knapsack constraints. Let $m\ge1$, and for every $r\in[m]$, let $c_r:U\to\mathbb R_{\ge0}$ be a cost function and $b_r>0$ a budget. A set $S$ is \emph{budget-feasible} if it is feasible in $\MM$ and $c_r(S)\coloneqq\sum_{x\in S}c_r(x)\le b_r$ for every $r\in[m]$. We seek a budget-feasible set of size exactly $k$ maximizing $f$, and denote the optimum by $\OPT$. An algorithm has \emph{$\alpha$-violation} if the returned set is feasible in $\MM$ and satisfies $c_r(S)\le\alpha b_r$ for every $r\in[m]$. We assume that $c_r(x)\le b_r$ for all $x$ and $r$, since other elements belong to no budget-feasible set.

The main idea is that \Cref{def:rep} allows an arbitrary weight function. Therefore, we can split the domain into classes, and compute a candidate set of each class with respect to a suitable order. We cannot ask for a candidate that dominates $o_i$ exactly in both weight and cost. Indeed, if the elements of $D$ have strictly increasing weights and strictly increasing costs in the free matroid, then every element is the only one that dominates itself, and the candidate set must be all of $D$. Thus, we round one of the two criteria.

\paragraph{One knapsack.} For a single knapsack, we round the weight and keep the cost exact.
\begin{theorem}\label{thm:oneknapsack}
For any $\eps\in(0,1)$, there is a deterministic $(1-1/e-\eps)$-approximation without violation for maximizing a nonnegative monotone submodular function over the sets of size exactly $k$ in a $t$-matchoid with one knapsack constraint, that runs in time $n^2\cdot 2^{\Oh((tk^2/\eps)\log(tk/\eps))}$.
\end{theorem}
We sketch the proof in \Cref{app:oneknapsack}.

\paragraph{Hardness for two knapsacks.} The following observation is due to Petr A.~Golovach. It shows that a violation is necessary for $m\ge2$. Recall that it is {\sf W[1]}-hard parameterized by $k$ to decide whether some $k$ of given positive integers $a_1,\ldots,a_n$ sum to exactly $T$~\cite{DowneyF95}.
\begin{observation}\label{obs:twoknapsacks}
Unless {\sf FPT} $=$ {\sf W[1]}, no algorithm running in time $g(k)\cdot n^{\Oh(1)}$ for a computable $g$ decides whether a budget-feasible set of size $k$ exists, already for $m=2$ and a uniform matroid.
\end{observation}
\begin{proof}
Let $M\coloneqq T+\max_xa_x$, $c_1(x)\coloneqq a_x$, $c_2(x)\coloneqq M-a_x$, $b_1\coloneqq T$ and $b_2\coloneqq kM-T$. A set $S$ of size $k$ satisfies $c_2(S)=kM-c_1(S)$, so it is budget-feasible if and only if $c_1(S)=T$.
\end{proof}
For $m=1$, \Cref{thm:oneknapsack} with $f(S)\coloneqq|S|$ decides this question in FPT time.

\paragraph{Multiple knapsacks.} For $m$ knapsacks, we round the costs and keep the weight exact.
\begin{theorem}\label{thm:multiknapsack}
For any $\eps\in(0,1)$ and $m\ge1$, there is a deterministic $(1-1/e-\eps)$-approximation with $(1+\eps)$-violation for maximizing a nonnegative submodular function over the sets of size exactly $k$ in a $t$-matchoid with $m$ knapsack constraints, that runs in time $n\cdot 2^{\Oh(((tk^2+mk)/\eps)\log(tk/\eps))}$.
\end{theorem}
We sketch the proof in \Cref{app:multiknapsack}.

\subsection{Matroid intersections, matchoids and budgets}\label{subsec:several}
\paragraph{Previous results.} We recalled the main previous results for these constraints in \Cref{sec:intro}. Further, for $t$-extendible systems, which contain $t$-matchoids, Feldman, Harshaw and Karbasi~\cite{FHK23} showed that the ratio $1/(t+1/2-\eps)$ requires exponentially many value queries. For a monotone function over the common independent sets of size exactly $k$ of two matroids, which include the bipartite perfect matchings, Chekuri, Rohwedder, Singer, Vondr\'ak and Zenklusen~\cite[Corollary~4]{CRSVZ26} obtained an $\Omega(1/\log k)$-approximation in quasi-polynomial time, and Belgi and Nutov~\cite[Corollary~12]{BN26} obtained the same ratio in polynomial time. With a knapsack constraint, Doron-Arad, Kulik and Shachnai~\cite{DKS23} obtained an FPT approximation scheme for linear objectives over a $t$-matchoid, and showed that solving this problem exactly is {\sf W[1]}-hard parameterized by $k$.

\paragraph{Our results.} The common independent sets of $t$ matroids form a $t$-matchoid. So do $t$-dimensional matchings and packings of sets of size at most $t$, with a uniform matroid of rank one for each coordinate value or each point, $b$-matchings with $t=2$, and rainbow matchings with $t=3$. Thus, \Cref{thm:main} gives the ratio $1-1/e-\eps$ over the sets of size exactly $k$ in all these structures. In particular, a matroid of rank $r$ is a $1$-matchoid whose feasible sets of size $r$ are its bases, so \Cref{thm:main} gives the ratio $1-1/e-\eps$ for nonnegative functions over the bases of a matroid in time $n\cdot2^{\Oh((r^2/\eps)\log(r/\eps))}$. For two matroids, we obtain the following corollary.
\begin{corollary}\label{cor:commonbases}
For any $\eps\in(0,1)$, there is a deterministic $(1-1/e-\eps)$-approximation for maximizing a nonnegative submodular function over the common independent sets of size exactly $k$ of two matroids, in time $n\cdot2^{\Oh((k^2/\eps)\log(k/\eps))}$.
\end{corollary}
A bipartite graph with a perfect matching of $k$ edges has $2k$ vertices and at most $k^2$ edges, so an exhaustive search runs in time $2^{\Oh(k\log k)}$. Thus, \Cref{cor:commonbases} is of interest for general matroids on large ground sets.

The matchings of a general graph with $n$ edges also form a $2$-matchoid, with a uniform matroid of rank one on the edges at every vertex. Thus, \Cref{thm:main} gives the ratio $1-1/e-\eps$ for nonnegative functions over the matchings of exactly $k$ edges in time $n\cdot2^{\Oh((k^2/\eps)\log(k/\eps))}$, whereas the graph may have many vertices, and an exhaustive search over the sets of $k$ edges takes time $n^{\Oh(k)}$. In polynomial time, Feldman, Naor, Schwartz and Ward~\cite{FNSW11} obtained the ratio $1/(2+\eps)$ for monotone functions over all matchings, which form a $2$-exchange system. For matchings of exactly $k$ edges, no constant ratio is achievable in polynomial time already in bipartite graphs, under the assumptions stated in \Cref{sec:intro}~\cite[Theorem~6]{CRSVZ26}.

\paragraph{Satisfiability.} In {\sc Max-SAT} with a cardinality constraint, we are given a CNF formula on a set $V$ of $n$ variables with $m$ clauses of positive weights, and an integer $k$. The task is to find an assignment that sets \emph{at most} $k$ variables to true and maximizes the total weight of the satisfied clauses. As a function of the set of true variables, this weight is in general neither monotone nor submodular, since a clause with a negative literal can become unsatisfied when a variable is set to true. Inamdar et al.~\cite{IJLSSU24} reduced this problem to {\sc Maximum $k$-Coverage} by a randomized reduction that preserves matroid constraints on the set of true variables, and Kundu, Saha, Saurabh and Upasana~\cite{KSSU26} gave a deterministic reduction. By slightly adapting the latter reduction, we obtain the following.
\begin{corollary}\label{cor:sat}
For any $\eps\in(0,1)$, there is a deterministic $(1-1/e-\eps)$-approximation for {\sc Max-SAT} in which the set of true variables must have size at most $k$ and be feasible in a given $t$-matchoid on $V$. Its running time is $2^{\Oh((tk^2/\eps)\log(tk/\eps))}\cdot L^{\Oh(1)}$, where $L$ is the size of the input.
\end{corollary}
We give the proof in \Cref{app:sat}.

\subsection{Fairness constraints}\label{subsec:fairness}
\paragraph{Fair matroid submodular maximization.} Let $V_1,\ldots,V_p$ be a partition of $U$ into \emph{colors}, with integers $0\le\ell_c\le u_c$ for every $c\in[p]$ such that $\sum_c\ell_c\le k$. A set $S$ is \emph{fair} if $\ell_c\le|S\cap V_c|\le u_c$ for every $c\in[p]$. Given a matroid ${\cal M}$, an integer $k$ and a submodular $f$, the task is to find a fair independent set of size exactly $k$ maximizing $f$. El Halabi, Tarnawski, Norouzi-Fard and Vuong~\cite{ElHalabi24} obtained the ratio $1-1/e$ with fairness satisfied in expectation, and, in polynomial time for general matroids, constant ratios otherwise only with violated lower bounds. They also observed that a streaming algorithm gives the ratio $1/2$ for a monotone function with exact bounds, in time exponential in the rank of the matroid, over the fair independent sets of any size. For a monotone function, Chekuri, Rohwedder, Singer, Vondr\'ak and Zenklusen~\cite[Theorem~8]{CRSVZ26} obtained an $\Omega(1/\log n)$-approximation in quasi-polynomial time with exact bounds. The problem contains the common bases of two partition matroids, so the hardness of Chekuri, Rohwedder, Singer, Vondr\'ak and Zenklusen~\cite{CRSVZ26} applies.

We use the following matroid, studied by El Halabi, Mitrovic, Norouzi-Fard, Tardos and Tarnawski~\cite{ElHalabi20}. Let ${\cal F}$ be the family of sets $S\subseteq U$ with $|S\cap V_c|\le u_c$ for every $c\in[p]$ and $\phi(S)\le k$, where $\phi(S)\coloneqq\sum_{c\in[p]}\max\{\ell_c,|S\cap V_c|\}$. The first statement of the following lemma is due to El Halabi, Mitrovic, Norouzi-Fard, Tardos and Tarnawski~\cite[Lemma~4.1]{ElHalabi20}, and we include a proof for completeness.
\begin{lemma}\label{lem:fairmatroid}
${\cal F}$ is the family of independent sets of a matroid. Further, a set of size $k$ belongs to ${\cal F}$ if and only if it is fair.
\end{lemma}
\begin{proof}
The family ${\cal F}$ contains $\emptyset$, since $\sum_c\ell_c\le k$, and it is hereditary, since $\phi$ is monotone. Let $S,T\in{\cal F}$ with $|S|<|T|$, and let $S_c\coloneqq S\cap V_c$ and $T_c\coloneqq T\cap V_c$. Let $P\coloneqq\{c:|S_c|<|T_c|\}$, which is nonempty. For $c\in P$ and $x\in T_c\setminus S_c$, we have $|S_c+x|\le|T_c|\le u_c$. If some $c\in P$ satisfies $|S_c|<\ell_c$, then $\phi(S+x)=\phi(S)$ for $x\in T_c\setminus S_c$, and $S+x\in{\cal F}$. Otherwise, let ${\sf def}(X)\coloneqq\sum_{c}\max\{0,\ell_c-|X\cap V_c|\}$, so that $\phi(X)=|X|+{\sf def}(X)$. Every color $c$ with $|S_c|<\ell_c$ is outside $P$, so $|T_c|\le|S_c|$, and hence ${\sf def}(T)\ge{\sf def}(S)$. Thus, $\phi(S)<|T|+{\sf def}(T)=\phi(T)\le k$, and $S+x\in{\cal F}$ for any $x\in T_c\setminus S_c$ with $c\in P$. For the second statement, a set $S$ of size $k$ with $|S_c|\le u_c$ for all $c$ satisfies $\phi(S)\le k$ if and only if ${\sf def}(S)=0$, i.e., if and only if $|S_c|\ge\ell_c$ for all $c$.
\end{proof}
By \Cref{lem:fairmatroid}, the fair independent sets of size $k$ are exactly the common independent sets of size $k$ of ${\cal M}$ and ${\cal F}$, and after $\Oh(n)$ preprocessing, which stores the color of every element and the sum $\sum_c\ell_c$, an independence query in ${\cal F}$ on a set $S$ takes time $\Oh(|S|)$. Every independence query of our algorithm is on a set of size at most $k+1$. Thus, \Cref{thm:main} with $t=2$ gives the following.
\begin{corollary}\label{cor:fair}
For any $\eps\in(0,1)$, there is a deterministic $(1-1/e-\eps)$-approximation for fair matroid submodular maximization with exact bounds and a nonnegative objective, in time $n\cdot2^{\Oh((k^2/\eps)\log(k/\eps))}$.
\end{corollary}

\paragraph{Multiwinner elections.} In multiwinner elections with diversity constraints~\cite{Bredereck18,CelisHV18}, a committee of size $k$ maximizes a monotone submodular score subject to lower and upper bounds on several attributes of the candidates, or upper bounds on overlapping groups. By \Cref{lem:fairmatroid}, every attribute with two-sided bounds gives one matroid. Upper bounds on groups in which every candidate belongs to at most $\Delta$ groups form a $\Delta$-matchoid of uniform matroids. Together, these constraints form a $t$-matchoid, where $t$ is the number of attributes with two-sided bounds plus $\Delta$. Thus, \Cref{thm:main} gives the ratio $1-1/e-\eps$ without violating any bound, whereas Celis, Huang and Vishnoi~\cite{CelisHV18} obtained the ratio $1/(\Delta+1)$ while violating the upper bounds by a factor of at most $2$, and showed that the ratio $\omega(\log\Delta/\Delta)$ is {\sf NP}-hard.

\subsection{Clustering with matroid and budget constraints}\label{subsec:clustering}
In {\sc Matroid Median}, the set of open facilities must be independent in a given matroid, and the task is to minimize the sum of distances of the clients to their nearest open facilities. Cohen-Addad, Gupta, Kumar, Lee and Li~\cite{CGKLL19} gave FPT approximations for {\sc $k$-Median} and {\sc $k$-Means}, parameterized by $k$. After guessing a leader client and a radius for each cluster of an optimal solution, they reduce the problem to maximizing a monotone submodular improvement function over the sets that contain exactly one facility of each of $k$ guessed balls. Their analysis uses only that the returned set contains exactly one facility of each ball, and that its improvement is at least $\alpha$ times that of an optimal solution. This gives the ratio $3-2\alpha+\Oh(\eps)$ for {\sc $k$-Median}, and the analysis for {\sc $k$-Means} is analogous. For $\alpha=1-1/e-\eps$, the ratios are $1+2/e+\Oh(\eps)$ for {\sc $k$-Median} and $1+8/e+\Oh(\eps)$ for {\sc $k$-Means}, which are tight under PIH. The reduction first replaces the clients by a core-set that preserves the cost of every set of $k$ facilities, so it allows further constraints on the facilities. The reduction is randomized, and hence so are the algorithms that we obtain from it.

For {\sc Matroid Median}, Cohen-Addad, Gupta, Kumar, Lee and Li~\cite{CGKLL19} used the $1/(2+\eps)$-approximation of Lee, Sviridenko and Vondr\'ak~\cite{LSV10} over two matroids, and claimed the ratio $2+\eps$, and similarly $3-2/(p+1)+\eps$ for the intersection of $p$ matroids. One step of this argument needs a common base of the two matroids, and we discuss it in \Cref{app:cgkll}. For the intersection of two matroids, Swamy~\cite{Swamy16} observed that no polynomial-time multiplicative approximation exists unless ${\sf P}={\sf NP}$.

We take one copy of each facility for each guessed ball that contains it. The sets with exactly one copy per ball are the bases of a partition matroid. A matroid constraint on the facilities becomes a matroid on the copies, in which the copies of a facility are parallel. A knapsack constraint on the facilities becomes a knapsack constraint on the copies. Copies of one facility in two balls only increase the cost, and an optimal solution uses distinct facilities in its balls. For the intersection of $p$ matroids, the resulting constraint is a $(p+1)$-matchoid with size exactly $k$. Thus, \Cref{thm:main,thm:oneknapsack,thm:multiknapsack} give the following.
\begin{corollary}\label{cor:median}
For any $\eps\in(0,1)$, there is a randomized $(1+2/e+\eps)$-approximation for {\sc $k$-Median}, and a randomized $(1+8/e+\eps)$-approximation for {\sc $k$-Means}, in time $g(k,p,m,\eps)\cdot n^{\Oh(1)}$, where the open facilities must be independent in each of $p$ given matroids, and (i) satisfy one knapsack constraint exactly, or (ii) satisfy $m$ knapsack constraints with violation $1+\eps$.
\end{corollary}
In particular, for {\sc Matroid Median}, the ratio $2+\eps$ was claimed in FPT time~\cite{CGKLL19} (see \Cref{app:cgkll}), the best ratio in polynomial time is $7.081$~\cite{KLS18}, and \Cref{cor:median} gives the ratio $1+2/e+\eps$ in FPT time. Since {\sc Matroid Median} contains {\sc $k$-Median}, this ratio is tight under PIH. With $m\ge2$ knapsack constraints, every budget is violated by a factor of at most $1+\eps$, and by \Cref{obs:twoknapsacks}, some violation is necessary unless {\sf FPT} $=$ {\sf W[1]}. More generally, in {\sc $(k,z)$-Clustering}, the cost of a client is its distance to the nearest open facility raised to the power $z\ge1$, so that $z=1$ and $z=2$ give {\sc $k$-Median} and {\sc $k$-Means}. The same analysis of Cohen-Addad, Gupta, Kumar, Lee and Li~\cite{CGKLL19} gives the ratio $3^z-(3^z-1)\alpha+\Oh(\eps)$ from an $\alpha$-approximation, which is $1+(3^z-1)/e+\Oh(\eps)$ for $\alpha=1-1/e-\eps$, with the same constraints as in \Cref{cor:median}.

Agrawal, Inamdar, Saurabh and Xue~\cite{AgrawalISX23} reduced {\sc $k$-Median} and {\sc $k$-Means} with $\zeta$ outliers to instances without outliers, and Jaiswal and Kumar~\cite{JaiswalK23} extended this reduction to constrained clustering. Their reduction is randomized, and maps an instance with $\zeta$ outliers to $((k+\zeta)/\eps)^{\Oh(\zeta)}$ instances without outliers, with a loss of a factor of $1+\eps$ in the ratio, with high probability. Since the constraints in \Cref{cor:median} concern only the open facilities, \Cref{cor:median} extends to the matroid versions of {\sc $k$-Median} and {\sc $k$-Means} with $\zeta$ outliers, with the same ratios with high probability, and a running time that is also FPT in $\zeta$.

\section{Open questions}\label{sec:open}
In this section, we state two questions left open by our results.

\paragraph{Polynomial time.} By \Cref{thm:main}, a $(1-1/e-\eps)$-approximation for monotone functions over the common independent sets of size at most $k$ of two matroids can be computed in FPT time. Is there a polynomial-time $(1-1/e)$-approximation for maximizing a monotone submodular function over the common independent sets of two matroids? The best known ratio in polynomial time is $1/(2+\eps)$~\cite{LSV10}. For the sets of size exactly $k$, Chekuri, Rohwedder, Singer, Vondr\'ak and Zenklusen~\cite{CRSVZ26} ruled out a constant ratio in polynomial time, under the assumptions stated in \Cref{sec:intro}.

\paragraph{Beyond matchoids.} A family ${\cal F}$ of subsets of $U$ is \emph{$t$-extendible}~\cite{Mestre06} if it is closed under taking subsets, and for all $A\subseteq B$ in ${\cal F}$ and $x\notin B$ with $A+x\in{\cal F}$, there is a set $Y\subseteq B\setminus A$ with $|Y|\le t$ and $(B\setminus Y)+x\in{\cal F}$. The feasible sets of a $t$-matchoid form a $t$-extendible family. For the sets of size exactly $k$, our results do not extend to $2$-extendible families, given by a membership oracle. Indeed, let $S_0\subseteq U$ be a set of size $k$, and let ${\cal F}$ consist of all sets of size at most $k-1$ and all subsets of $S_0$. Then, ${\cal F}$ is $2$-extendible, and $S_0$ is the only set of size $k$ in ${\cal F}$. Thus, if $S_0$ is unknown, every deterministic algorithm needs at least $\binom{n}{k}-1$ queries in the worst case to find a set of size $k$ in ${\cal F}$. Is there a $(1-1/e-\eps)$-approximation in FPT time for maximizing a monotone submodular function over the sets of size at most $k$ in a $t$-extendible family?

\paragraph{Acknowledgments.} The author thanks Ariel Kulik for an initial discussion about $(1-1/e)$-approximations, and Petr A.~Golovach for the reduction in \Cref{obs:twoknapsacks}. The author is also deeply grateful to Saket Saurabh, whose teaching introduced the author to representative families and their applications in parameterized algorithms, and left the author with a fascination for them that has lasted ever since.

\bibliographystyle{alpha}
\bibliography{matchoid}

\appendix
\section{Proofs for knapsack constraints}\label{app:knapsack}
In this section, we sketch the proofs of \Cref{thm:oneknapsack,thm:multiknapsack}. We use the notation of \Cref{sec:knapsack}.
\subsection{One knapsack}\label{app:oneknapsack}
\begin{proof}[Proof sketch of \Cref{thm:oneknapsack}]
Let $c\coloneqq c_1$, let $S^\star$ be an optimal budget-feasible set, and let $v\coloneqq\max_{x\in S^\star}f(\{x\})$. We run the algorithm of \Cref{sec:alg} with the modifications below once for each of the $n$ values $f(\{x\})$, $x\in U$, as a guess for $v$. Let $A\coloneqq S^\star\cap C_0$ and $O\coloneqq S^\star\setminus A$ as in \Cref{sec:analysis}. For the correct guess, monotonicity gives $v\le\OPT$, and submodularity gives $0\le w(o_i)\le f(\{o_i\})-f(\emptyset)\le v$ at every update. Let $N\coloneqq\lceil k/\eps\rceil$ and $\gamma\coloneqq\eps v/k$. The \emph{level} of $x$ is ${\sf level}(x)\coloneqq\min\{N,\lfloor w(x)/\gamma\rfloor\}$ if $v>0$, and ${\sf level}(x)\coloneqq N$ if $v=0$. At an update of row $i$, the candidate set is $C\coloneqq\bigcup_{p=0}^{N}\findcand(D_i^p,-c)$, where $D_i^p\coloneqq\{x\in D_i:{\sf level}(x)\ge p\}$. Among the sets returned in line~\ref{lin:base} of \Cref{alg:search} and at the leaves, we keep only the budget-feasible ones.

Since $w(o_i)\ge0$ at every update, the proof of \Cref{lem:branch}, applied to the output of \findcand on $D_i^p$ with the weights $-c$, where $p\coloneqq{\sf level}(o_i)$, gives a branch that leaves no cell empty, and on which the update of row $i$ writes an element $y$ with $c(y)\le c(o_i)$, $\varphi_{i,j}(y)\le\delta$ and $w(y)\ge p\gamma>w(o_i)-\gamma$. Thus, every entry of row $i$ costs at most $c(o_i)$, so every outcome satisfies $c(A\cup R)\le c(S^\star)\le b_1$. Further, the final shadow solution is $R$, so the set $T$ given by \Cref{lem:complete} is empty. In \eqref{eqn:progress}, each round loses at most $s\gamma\le\eps v\le\eps\OPT$, so the proof of \Cref{lem:progress} gives $V_\lambda\ge(1-1/e-1/(2\lambda))(1-\eta-\eps)\OPT$. As in the proof of \Cref{thm:main}, the returned value is at least $(1-\eta)(1-1/e-1/(2\lambda))(1-\eta-\eps)\OPT\ge(1-1/e-2\eps)\OPT$, and we replace $\eps$ by $\eps/2$. The candidate sets grow by a factor of $N+1$, and guessing adds a factor of $n$.
\end{proof}

\subsection{Multiple knapsacks}\label{app:multiknapsack}
\begin{proof}[Proof sketch of \Cref{thm:multiknapsack}]
Let $N\coloneqq\lceil k/\eps\rceil$ and $\hat c_r(x)\coloneqq\lceil k c_r(x)/(\eps b_r)\rceil\in\{0,\ldots,N\}$. For a set $D$ and a vector $\sigma\in\{0,\ldots,N\}^m$, let $D^\sigma$ be the set of elements $x\in D$ with $\hat c_r(x)\le\sigma_r$ for all $r$. We take the reserve set $C_0\coloneqq\bigcup_\sigma\findcand(U_\emptyset^\sigma,0)$ and the candidate set $C\coloneqq\bigcup_\sigma\findcand(D_i^\sigma,w)$, and among the sets returned in line~\ref{lin:base} of \Cref{alg:search} and at the leaves, we keep only the sets $S$ with $c_r(S)\le(1+\eps)b_r$ for all $r$. Let $S^\star$ be an optimal budget-feasible set, $A\coloneqq S^\star\cap C_0$ and $O\coloneqq S^\star\setminus A$. For $\sigma\coloneqq\hat c(o_i)$, the candidate $y$ of \Cref{lem:branch} can be taken from $D_i^\sigma$. Similarly, in the proof of \Cref{lem:complete}, the element $y_p$ can be taken from $U_\emptyset^\sigma$ for $\sigma\coloneqq\hat c(o_{i_p})$. In both cases, the element $y$ that replaces an element $o\in O$ satisfies $c_r(y)\le\eps b_r\hat c_r(o)/k<c_r(o)+\eps b_r/k$. Since $S^\star$ is budget-feasible and $s\le k$, the set $A\cup R\cup T$ given by \Cref{lem:complete} satisfies $c_r(A\cup R\cup T)\le(1+\eps)b_r$ for every $r$. The rest of the analysis does not involve costs. The candidate sets and the reserve set grow by a factor of $(N+1)^m$, which adds $\Oh(m\log(k/\eps))$ to the logarithms of the number of children of a node and of $|C_0|+1$.
\end{proof}

\section{Proof of \Cref{cor:sat}}\label{app:sat}
In this section, we adapt the reduction of Kundu, Saha, Saurabh and Upasana~\cite[Algorithm~7]{KSSU26} and prove \Cref{cor:sat}. We use the notation of the paragraph on satisfiability in \Cref{sec:applications}.
\begin{proof}[Proof of \Cref{cor:sat}]
For $S\subseteq V$, let ${\sf val}(S)$ denote the total weight of the clauses satisfied by the assignment that sets exactly the variables of $S$ to true. For a clause $c$, let ${\sf neg}(c)$ denote the set of variables that occur negatively in $c$. Let $S^\star$ be an optimal solution and $\OPT\coloneqq{\sf val}(S^\star)$. Note that $\emptyset$ is feasible. If $\OPT=0$, then $\emptyset$ is optimal. Otherwise, $w_{\min}\le\OPT\le W$, where $w_{\min}$ and $W$ are the minimum and the total weight of the clauses. Thus, some value $\rho$ of the form $W(1-\eps/2)^i$ with $0\le i\le\lceil\log_{1/(1-\eps/2)}(W/w_{\min})\rceil$ satisfies $(1-\eps/2)\OPT\le\rho\le\OPT$, and there are $\Oh(1+\eps^{-1}\log(W/w_{\min}))$ such values. We run the following procedure for each of them, and return the feasible set $S$ of maximum value ${\sf val}(S)$ found. We describe the procedure for the value $\rho$ above.

Let ${\cal C}_0$ be the set of clauses $c$ with $|{\sf neg}(c)|>k$, which are satisfied by every assignment with at most $k$ true variables, and let ${\cal C}_1$ be the set of the other clauses. Following Kundu et al.~\cite[Algorithm~7]{KSSU26}, let $\tau\coloneqq\eps\rho/(4k)$, and for $Y\subseteq V$ and $x\in Y$, let $\deg_Y(x)$ be the sum of $w(c)/|{\sf neg}(c)\cap Y|$ over the clauses $c\in{\cal C}_1$ with $x\in{\sf neg}(c)$. Starting from $Y\coloneqq V$, the procedure repeatedly removes from $Y$ an element $x$ with $\deg_Y(x)>\tau$. Let $Y_{\rm low}$ be the final set $Y$, and let $Z\coloneqq V\setminus Y_{\rm low}$. Since $\deg_Y(x)$ does not decrease when $Y$ shrinks, and $|{\sf neg}(c)|\le k$ for $c\in{\cal C}_1$, every $x\in Z$ satisfies $\deg_V(x)\ge\tau/k$~\cite[Claim~12.2]{KSSU26}.

Suppose first that $|Z|\ge\lceil4k^2/\eps\rceil+k$. Every assignment with at most $k$ true variables sets a set $Z'\subseteq Z$ of $\lceil4k^2/\eps\rceil$ variables to false, and it satisfies every clause $c\in{\cal C}_1$ with ${\sf neg}(c)\cap Z'\neq\emptyset$. The total weight of these clauses is at least $\sum_{x\in Z'}\deg_V(x)\ge(4k^2/\eps)\cdot\tau/k=\rho$~\cite[Claim~12.3]{KSSU26}. In this case, the procedure returns $\emptyset$, and ${\sf val}(\emptyset)\ge\rho\ge(1-\eps/2)\OPT$.

Otherwise, let ${\cal D}\subseteq{\cal C}_1$ be the set of clauses $c$ with ${\sf neg}(c)\cap Y_{\rm low}\neq\emptyset$. Every assignment whose set $S$ of true variables has size at most $k$ leaves clauses of ${\cal D}$ of total weight at most $\sum_{x\in S\cap Y_{\rm low}}\deg_{Y_{\rm low}}(x)\le k\tau\le\eps\OPT/4$ unsatisfied~\cite[Lemma~12.11]{KSSU26}. Every clause of ${\cal C}_1\setminus{\cal D}$ has all its negative literals in $Z$. For every feasible set $Q\subseteq Z$ with $|Q|\le k$, the procedure does the following. Let $N_Q$ be the total weight of the clauses in ${\cal C}_1\setminus{\cal D}$ that are satisfied by setting the variables of $Q$ to true and those of $Z\setminus Q$ to false, and for $S\subseteq V\setminus Z$, let $g_Q(S)$ be $N_Q$ plus the total weight of the other clauses of ${\cal C}_1\setminus{\cal D}$ that contain a positive literal of a variable in $S$. Then, $g_Q$ is a nonnegative monotone submodular function, and for every $S\subseteq V\setminus Z$,
\[
w({\cal C}_0)+w({\cal D})-\eps\OPT/4+g_Q(S)\le{\sf val}(Q\cup S)\le w({\cal C}_0)+w({\cal D})+g_Q(S),
\]
if $|Q\cup S|\le k$. The sets $S\subseteq V\setminus Z$ such that $Q\cup S$ is feasible form a $t$-matchoid, obtained by contracting $Q$ in every matroid. The procedure applies \Cref{thm:main} with $\eps/2$ to $g_Q$ over this matchoid, for every size $k'\le k-|Q|$, and keeps the best set $Q\cup S$ found.

Consider $Q^\star\coloneqq S^\star\cap Z$ and $S'\coloneqq S^\star\setminus Z$. For $Q=Q^\star$, the procedure finds a set $S$ with $g_{Q^\star}(S)\ge(1-1/e-\eps/2)g_{Q^\star}(S')$. By the two bounds above,
\[
{\sf val}(Q^\star\cup S)\ge(1-1/e-\eps/2)\big(w({\cal C}_0)+w({\cal D})+g_{Q^\star}(S')\big)-\eps\OPT/4\ge(1-1/e-\eps/2)\OPT-\eps\OPT/4,
\]
which is at least $(1-1/e-\eps)\OPT$. There are at most $(|Z|+1)^k=2^{\Oh(k\log(k/\eps))}$ sets $Q$, and every value query to $g_Q$ takes time $L^{\Oh(1)}$, which gives the running time.
\end{proof}

\section{On the ratio for {\sc Matroid Median} via two matroids}\label{app:cgkll}
In this section, we discuss the step of Cohen-Addad, Gupta, Kumar, Lee and Li~\cite[Appendix~C.2]{CGKLL19} that gives the ratio $2+\eps$ for {\sc Matroid Median}. One step of its proof needs a further argument, and we describe what the framework of~\cite{CGKLL19} gives without it.

\paragraph{The framework.} We recall the framework of~\cite{CGKLL19}. The algorithm guesses a leader client $\ell_i$ and a radius $R_i$ for every facility of an optimal solution $F^\star$, and lets $F_i$ be the set of facilities at distance about $R_i$ from $\ell_i$, after copying facilities so that $F_1,\ldots,F_k$ are disjoint. For every $i$, it adds a fictitious facility $f'_i$ at distance $2R_i$ from every facility of $F_i$, with the other distances given by shortest paths. Let $F'\coloneqq\{f'_1,\ldots,f'_k\}$, and for a set $S$ of facilities, let ${\sf improv}(S)\coloneqq{\sf cost}(F')-{\sf cost}(S\cup F')$, which is a monotone submodular function. If $S$ contains exactly one facility of every $F_i$, then ${\sf cost}(S\cup F')={\sf cost}(S)$~\cite[Claim~12]{CGKLL19}, and for the correct guess, ${\sf cost}(F')\le(3+2\eps)\OPT$~\cite[Claim~13]{CGKLL19}. Thus, if $S$ contains exactly one facility of every $F_i$ and ${\sf improv}(S)\ge\alpha\cdot{\sf improv}(F^\star)$, then
\[
{\sf cost}(S)={\sf cost}(F')-{\sf improv}(S)\le(1-\alpha)\,{\sf cost}(F')+\alpha\cdot{\sf cost}(F^\star)\le(3-2\alpha+\Oh(\eps))\OPT.
\]
For {\sc $k$-Median}, the sets $F_i$ define a partition matroid, and the $(1-1/e)$-approximation of~\cite{Calinescu} returns a base of it, i.e., a set with exactly one facility of every $F_i$.

\paragraph{The step for two matroids.} For {\sc Matroid Median}, the algorithm of~\cite[Appendix~C.2]{CGKLL19} maximizes ${\sf improv}$ over the common independent sets of this partition matroid and the matroid of the instance, using the $1/(2+\eps)$-approximation of Lee, Sviridenko and Vondr\'ak~\cite{LSV10}. This algorithm returns a common independent set, which may contain no facility of some set $F_i$. For such a set $S$, Claim~12 of~\cite{CGKLL19} does not apply, and ${\sf cost}(S\cup F')$ can be much smaller than ${\sf cost}(S)$, since the facility $f'_i$ still serves the clients near $\ell_i$. Further, a common independent set of two matroids need not be contained in a common base, so the returned set cannot always be completed. The following example shows that on the correct guess, even an exact maximizer of ${\sf improv}$ over the common independent sets can have an unbounded ratio.

Let $R\ge2$ and $W\ge1$ be integers, and let $D$ be large. Consider points $\ell_1,a,b,\ell_2,c$ with $d(\ell_1,a)=d(\ell_1,b)=R$, $d(a,b)=2R$, $d(\ell_2,c)=1$, and distance $D$ between every point of $\{\ell_1,a,b\}$ and every point of $\{\ell_2,c\}$. The clients are $\ell_1$ and $\ell_2$, and $W$ clients located at $a$. The facilities are $a$, $b$ and $c$, and the bases of the matroid are $\{a,b\}$ and $\{b,c\}$. For large $D$, the optimal solution is $F^\star=\{b,c\}$ of cost $R+2RW+1$, its leaders are $\ell_1$ and $\ell_2$ with radii $R$ and $1$, and hence $F_1=\{a,b\}$ and $F_2=\{c\}$. Then, $d(\ell_1,f'_1)=3R$, $d(a,f'_1)=2R$ and $d(\ell_2,f'_2)=3$, so ${\sf cost}(F')=3R+2RW+3$. The common independent sets are $\emptyset$, $\{a\}$, $\{b\}$, $\{c\}$ and $\{b,c\}$, with ${\sf improv}(\{a\})=2R(W+1)$, ${\sf improv}(\{b\})=2R$, ${\sf improv}(\{c\})=2$ and ${\sf improv}(\{b,c\})=2R+2$. Hence, the maximizer is $\{a\}$, whose cost $R+D$ is unbounded relative to $\OPT=R+2RW+1$ as $D$ grows. In this instance, another guess, with leader $a$, finds $F^\star$, and the algorithm returns the best set over all guesses. We do not know an instance on which every guess fails. The same step appears in the ratio $3-2/(p+1)+\eps$ claimed in~\cite[Appendix~C.2]{CGKLL19} for the intersection of $p$ matroids.

\paragraph{What the framework gives.} On the correct guess, $F^\star$ is a common base of the two matroids, so a common base $B$ can be found by matroid intersection in polynomial time. By Claims~12 and~13 of~\cite{CGKLL19}, we have ${\sf cost}(B)={\sf cost}(B\cup F')\le{\sf cost}(F')\le(3+2\eps)\OPT$, which gives the ratio $3+2\eps$ in FPT time. To obtain the ratio $3-2\alpha+\Oh(\eps)$ with a constant $\alpha>0$, the framework needs an $\alpha$-approximation for maximizing a monotone submodular function over the common bases of two matroids. For general monotone submodular functions, Chekuri, Rohwedder, Singer, Vondr\'ak and Zenklusen~\cite[Theorem~6]{CRSVZ26} ruled out such an algorithm in quasi-polynomial time under the assumptions stated in \Cref{sec:intro}. In FPT time, \Cref{thm:main} gives $\alpha=1-1/e-\eps$, and hence the ratio $1+2/e+\eps$ of \Cref{cor:median}.
\end{document}